\documentclass[aps,prl,reprint,twocolumn,superscriptaddress,preprintnumbers,nofootinbib,nobalancelastpage]{revtex4-1}

\usepackage{amsthm}
\usepackage{amsmath}
\usepackage{graphicx}
\usepackage{slashed}
\usepackage{amssymb}
\usepackage{float}
\usepackage[utf8]{inputenc}
\usepackage[T1]{fontenc}
\usepackage[hyperindex,breaklinks,colorlinks=True, citecolor=blue,urlcolor=blue,linkcolor=blue]{hyperref}
\usepackage[dvipsnames]{xcolor}
\usepackage[normalem]{ulem}
\usepackage{cancel}
\usepackage[normalem]{ulem}
\usepackage{bbm}

\begin{document}

\date{\today}

\title{Dynamics of Color Screening in Strongly Coupled Plasmas}

\author{Evan Craft}
\email{evan.craft@yale.edu}
\affiliation{Department of Physics, Yale University, New Haven, CT 06511, USA}

\author{Bruno Scheihing-Hitschfeld}
\email{bscheihi@kitp.ucsb.edu}
\affiliation{Kavli Institute for Theoretical Physics, University of California, Santa Barbara, California 93106, USA}

\begin{abstract}
    We consider the thermal average of singlet-to-singlet transition amplitudes of a heavy quark-antiquark pair propagating through a strongly coupled gauge theory plasma. We discuss their calculation in coordinate and momentum space in theories with a holographic dual and address a long-standing puzzle regarding the calculation of the imaginary part of the quark-antiquark potential in such theories. The result of our calculation establishes a clear transition between a regime dominated by bound state physics to a regime dominated by open heavy quark physics, at the level of real-time quantum-mechanical amplitudes in a strongly coupled quantum field theory.
\end{abstract}

\maketitle

Non-Abelian gauge theories at sufficiently high temperature enter a deconfined phase of matter whose real-time dynamics governs, and can be revealed by, the formation and fate of bound states of heavy color charges within it. Quantifying these processes, particularly at strong coupling, is a fundamental question about the real-time dynamics of gauge theories at finite temperature.

A physical setting for this question is a heavy quark-antiquark pair propagating through quark-gluon plasma (QGP), from which quarkonium states can form, remain bound, or dissociate. Relativistic heavy-ion collision experiments produce heavy quarks together with strongly coupled QGP, and measurements of quarkonium suppression~\cite{CMS:2023lfu,LHCb:2024hrk,ALICE:2023hou,STAR:2025imj} indicate that dynamical dissociation and regeneration processes are essential to describing how heavy quark-antiquark pairs evolve in QGP~\cite{Thews:2000rj,Andronic:2007bi,Rothkopf:2019ipj,Akamatsu:2020ypb,Sharma:2021vvu,Yao:2021lus,Andronic:2024oxz}. In quantum chromodynamics (QCD), computing these processes from first principles at strong coupling remains an open problem.

A natural object of study is a transition amplitude that tracks the state of a pair of heavy color charges, separated by a distance $r$ and prepared in a color-singlet configuration, together with the evolution of the surrounding medium. After some time $t$ has passed, the quantum-mechanical amplitude that follows from this setup is a closed rectangular Wilson loop~\cite{Wilson:1974sk} in spacetime that keeps track of the gauge field configuration and its fluctuations. This amplitude then naturally gives rise to a potential
\begin{equation}
    W_{\Box}(t,r) \sim e^{ - i V(r) t} \, , \label{eq:potential-schematic}
\end{equation}
defined from the $t$-extensive part in the exponent of the expectation value.\footnote{In addition to the rectangular Wilson loop, which selects color-singlet initial states, another definition of the potential exists in imaginary (Euclidean) time in terms of the correlation function of two Polyakov loops, which encodes a sum over singlet and octet configurations and is guaranteed to be real from its definition.}

At weak coupling, perturbative thermal QCD calculations~\cite{Laine:2006ns,Beraudo:2007ky,Brambilla:2008cx} showed, in addition to screening the real, attractive Coulomb force that is present at zero temperature via the generation of a Debye (thermal) mass, that the thermal potential develops an imaginary part as $r$ is increased from zero, revealing a nonzero decay rate that governs the real-time evolution of the amplitude at late times. 
Soon after, the question of whether an imaginary part developed in the same real-time Wilson loop expectation value for strongly coupled quantum field theories  with a holographic dual was investigated via a variety of different methods, including analytically continuing from spatial separations below a critical value~\cite{Albacete:2008dz}, analytically continuing from Euclidean signature~\cite{Hayata:2012rw}, and obtaining the imaginary part induced via fluctuations of the worldsheet near the horizon~\cite{Noronha:2009da,BitaghsirFadafan:2013vrf,Finazzo:2013rqy}. 
However, the physical interpretation of these calculations raised questions: all of them employed analytic continuations or complex worldsheets as mathematical devices to obtain a result, but these complex configurations were formulated as prescriptions, not as necessary consequences of a direct calculation of the Wilson loop in a real-time path integral.

In this \textit{Letter}, we compute the Wilson loop~\eqref{eq:potential-schematic} in strongly coupled $\mathcal{N} =4$ super-Yang--Mills (SYM) plasma directly in terms of the underlying string configurations in the real-time path integral that defines it. We show, by way of the AdS/CFT correspondence~\cite{Maldacena:1997re,Maldacena:1998im,Witten:1998qj,Rey:1998ik,Drukker:1999zq}, that string configurations can be associated to every momentum transfer rate that may be exchanged between the heavy quarks, and that examining the dynamics in this way reveals a previously unnoticed contributing saddle. The new saddle, which was absent in all of the previous calculations, corresponds to a string configuration that touches the horizon in the AdS bulk. Each half between the boundary and horizon of this string has the exact same profile as one describing individual heavy quark transport, given in~\cite{Rajagopal:2025ukd}. This new saddle signals that the underlying dynamics transitions away from being governed only by bound state physics, 
and points the way to a dynamical picture where bound states and energy loss may be treated simultaneously.

\textit{Transition amplitudes of quark-antiquark pairs.}
The Wilson loop configuration~\eqref{eq:potential-schematic} is naturally understood as a singlet-to-singlet transition amplitude in the medium. Namely, we may consider a gauge-invariant singlet configuration at an initial time and fixed spatial separation, let it propagate through the medium, and project onto another gauge singlet configuration. We then have the real time Green's function
\begin{equation}
G_{s}(t,\vec{x}',\vec{y}',\vec{x},\vec{y}) = \Big\langle O_{s}(t,\vec{x}',\vec{y}') O_{s}^{\dagger}(0,\vec{x},\vec{y}) \Big\rangle \label{eq:green}
\end{equation}
for a chosen singlet operator $O_{s}$ 
whose arguments reflect the position of heavy (anti)quark fields in its composition. One such bilocal operator is the one where their color indices connected by a straight spatial Wilson line.
For concreteness, we will focus on this particular case. That being said, the large time properties of the amplitude should be insensitive to the precise form of the initial and final state. {{This becomes clear in practical calculations (like the one we will carry out in what follows) because of the appearance of contributions to the path integral that are manifestly coming from intermediate times in the dynamics without sensitivity to the details of the initial and final state.}}

We work in the static limit, i.e. at leading order in the $1/M$ expansion, and we assume the physical situation where the pair is at rest relative to the medium. In this case, the Fourier transform of the Green's function~\eqref{eq:green} determines a momentum-dependent singlet-to-singlet transition amplitude
\begin{align}
    &\tilde{G}_{s}(t,\vec{k}',\vec{q'},\vec{k},\vec{q}) \nonumber \\ 
    &= \delta^{3}(\vec{P}_{\text{out}} -\vec{P}_{\text{in}})
    \int d^3{\vec{r}} \, e^{i (\vec{p}_{\text{out}} - \vec{p}_{\text{in}}) \cdot \vec{r} }  \, W_{\Box}(t,r) \, ,   \label{eq:amplitude-momentum}
\end{align}
with $\vec{P}$ and $\vec{p}$ the total and relative momentum of the pair described by each gauge-invariant bilocal. Here the transition amplitude $W_{\Box}(t,r)$ arises from the correlator in this limit as
\begin{equation}
G_{s}(t,\vec{x}',\vec{y}',\vec{x},\vec{y}) \sim \delta^{3}(\vec{x}'-\vec{x}) \delta^{3}(\vec{y}'-\vec{y})  W_{\Box}(t,r) \, , \label{eq:prop-delta}
\end{equation}
where the static ($M \to \infty$) limit fixes $\vec{x}' = \vec{x}$ and $\vec{y}' = \vec{y}$. The timelike segments of the Wilson loop arise at these fixed positions from time evolution of the static color sources, while the spatial links arise from each gauge-invariant singlet operator. For our purposes, the Lagrangian density that describes this dynamics is that of Heavy Quark Effective Theory~\cite{Georgi:1990um}.

We now emphasize two properties concerning the momentum-dependent amplitude of~\eqref{eq:amplitude-momentum}:
\begin{enumerate}
	\item The change in the relative momentum of the heavy quark-antiquark pair, $\vec{p}_{\text{out}} - \vec{p}_{\text{in}}$, is Fourier-conjugate to the spatial separation between the two long timelike Wilson lines in $W_{\Box}(t,r)$.
	\item By construction, it only describes situations where the total momentum of the pair remains the same.
\end{enumerate}
The first will be essential in what follows, as it provides interpretability to the intermediate steps of our calculation by giving physical meaning to complex string configurations in terms of the rate of momentum exchange that determines them. 
The second property is central to the interpretation of $W_\Box(t,r)$ and distinguishes it qualitatively from the common definition of the potential through the Polyakov-loop correlator, as we discuss in the End Matter.
We will see how this observation points the way for future directions of study when we present our conclusions.

\textit{String theory calculation of the singlet-to-singlet amplitude.}
The expectation value of our Wilson loop in $\mathcal{N}=4$ SYM can be evaluated in terms of the action of a string propagating through an asymptotically AdS${}_5 \times S_5$ background ~\cite{Maldacena:1998im,Rey:1998ik,Drukker:1999zq}. A finite-temperature state in the gauge theory is described in the dual picture by a black brane located at a certain point in the bulk. The string propagates on the background given by the metric
\begin{equation}
    ds^2 = \frac{R^2}{z^2} \Big[ - f(z) dt^2 + d\vec{x}^2 + \frac{dz^2}{f(z)} + z^2 d\Omega_5^2 \Big] \, ,
\end{equation}
where $f(z) = 1 - (\pi T z)^4$, and $T$ is the temperature. The $z$ coordinate goes from $0$ (the ``boundary'') to $1/(\pi T)$ (the ``horizon'').
Wilson loops can be calculated as
\begin{equation}
    W_{\Box}(t,r) = \int D\Sigma \, e^{i S[\Sigma]} \overset{\substack{{\rm saddle} \\ {\rm point} \\ {\rm approx.} \\ (\sqrt{\lambda} \to \infty) }}{=} e^{i S[\bar{\Sigma}] } \label{eq:AdS-CFT}
\end{equation}
where the string action $S[\Sigma]$ is the Nambu-Goto action
\begin{equation}
    S = - \frac{1}{2\pi \alpha'} \int d\sigma d\tau \sqrt{- \det \left( g_{\mu\nu} \partial_\alpha X^\mu \partial_\beta X^\nu \right)} \, ,
\end{equation}
and $X^\mu(\tau, \sigma)$ is the coordinate vector that parametrizes the surface $\Sigma$. The strong coupling limit $R^2/\alpha' = \sqrt{\lambda} \to \infty $ makes the path integral dominated by solutions to the classical Nambu-Goto equations of motion. The boundary of this surface is the path the Wilson loop goes over together with a path on the ``internal'' $S_5$ coordinates, where we take the string to be fixed at a point. We thus take the parametrization
\begin{equation}
    X^\mu = \Big[t=\tau, x_{1}=x(z), x_2= 0, x_3= 0, x_{4}=z \Big] \, . \label{eq:X-param}
\end{equation}
By symmetry, there exists a maximal value $z = z_{\rm max}$ that marks where the two "sides'' of the string meet to form a smooth surface, satisfying
\begin{equation}
    \int_0^{z_{\rm max}} dz \, x'(z) = r/2 \, ,
\end{equation}
where $dz/dx = 0$ at $z = z_{\rm max}$. This turning point connecting both sides of the configuration at $z = z_{\rm max} \leq (\pi T)^{-1}$ rules out disjoint configurations, which would be allowed if the boundary path were made up of two disjoint loops (as for the correlator of two Polyakov loops~\cite{Brandhuber:1998bs,Rey:1998bq,Bak:2007fk}).

In terms of the parametrization~\eqref{eq:X-param}, the Nambu-Goto action is then written as
\begin{equation}
    S[x] = - \frac{\sqrt{\lambda} t}{\pi} \int_0^{z_{\rm max}} \frac{dz}{z^2} \sqrt{1 + f(z) x'^2}
\end{equation}
where both sides of the surface are accounted for. From the Euler-Lagrange equations there is a conserved quantity
\begin{equation}
    C = \frac{\partial}{\partial x'} \left[ \frac{\sqrt{1 + f x'^2}}{z^2} \right] = \frac{f x'}{z^2 \sqrt{1 + f x'^2}} \, ,
\end{equation}
which one can use to solve for $x'$:
\begin{equation}
    x'(z) = \frac{C z^2}{\sqrt{(f(z) - C^2 z^4 )f(z)}} \, . \label{eq:x-eom}
\end{equation}

The integral of motion $C = \partial \mathcal{L}/\partial x'$ is a conserved momentum on the worldsheet in the gravitational description. It admits a natural interpretation in terms of field theory variables, as shown below. Instead of using the equations of motion to find configurations that satisfy the boundary conditions, we impose the boundary conditions via a Lagrange multiplier in the path integral (denoted $C$), which gives a modified action
\begin{align}
    &S[x';C] = \nonumber \\ &- \frac{\sqrt{\lambda} t}{\pi} \left[ \int \frac{dz}{z^2} \sqrt{1 + f(z) x'^2} + C \left( \frac{r}{2} - \int dz x' \right) \right] \, , \label{eq:S-mod}
\end{align}
where $x'$ satisfies the smoothness requirement $dz/dx = 0$ at some $z = z_{\rm max}$.

We now interpret $C$ directly in terms of field theory quantities. The only dependence of~\eqref{eq:S-mod} on $r$ is through the combination $\sqrt{\lambda} t C r/(2\pi)$. Comparing with the amplitude~\eqref{eq:amplitude-momentum}, we conclude that $C$ is proportional to the rate of momentum transfer per unit of time entering the Fourier transform of the Wilson loop. 

The value of $z_{\rm max}$ consistent with the equation of motion for $x'(z)$ is either given by
\begin{equation}
    z_{\rm max}^{-} = ( (\pi T)^4 + C^2 )^{-1/4} 
    \,\, \text{or} \,\, z_{\rm max}^{+} = (\pi T)^{-1} \, .
    \label{eq:z-max}
\end{equation}
Here $z_{\rm max}^{+}$ is at the horizon, $z = (\pi T)^{-1}$, as the relative velocity between the quark and the medium is zero (for the finite velocity generalization see~\cite{Rajagopal:2025ukd}).

Due to the two different extremal configurations of $x'(z)$ for each value of $C$, distinguished by the values of $z_{\rm max}$, we have to consider two different saddles and therefore two different values of $r$ that may be selected for a given $C$. In either case, the action resulting from carrying out the integral over $x'$ at fixed $C$ is
\begin{equation}
    S(C) = - \frac{\sqrt{\lambda} t}{\pi} \left[ \frac{r C}{2} +  \int_0^{z_{\rm max}} \frac{dz}{z^2} \sqrt{ \frac{1-(z/z_{\rm max}^-)^4}{1 - z^4 } } \right] \, . \label{eq:action-C}
\end{equation}

\begin{figure}
    \centering
    \includegraphics[width=0.98\linewidth]{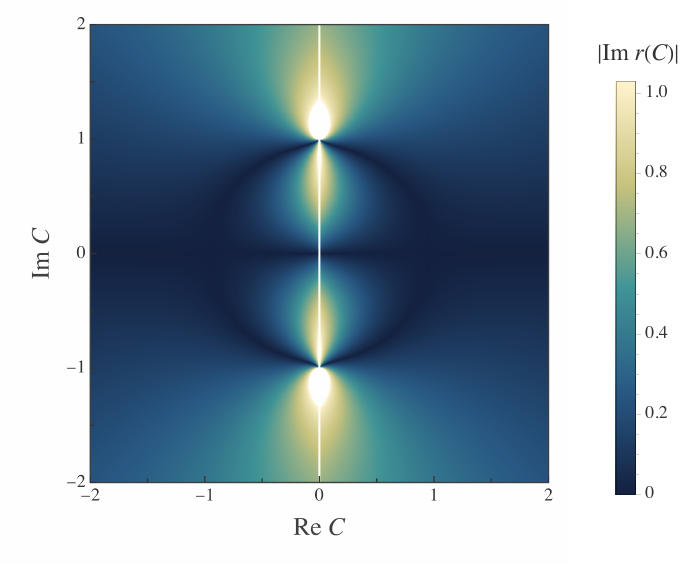}
    \caption{\label{fig:contour-zminus} Absolute value of the imaginary part of the l.h.s of~\eqref{eq:L-C-zminus}. The real line, together with two semicircle-like segments between $-i$ and $i$, are the regions where this imaginary part vanishes and define candidate saddle points at real spatial separation between the {{Wilson lines in the Wilson loop}}~\eqref{eq:amplitude-momentum}. There are branching points along the real $C$ axis where the two semicircular-like segments intersect.}
\end{figure}

\textit{The quark-antiquark potential.}
The saddle corresponding to $z_{\rm max} = z_{\rm max}^-$ was studied in~\cite{Albacete:2008dz}. In this configuration the string turns back towards the boundary at its earliest opportunity (note $z_{\rm max}^- < z_{\rm max}^+$ for real $C$), or the analytic continuation thereof. Extremizing the action $S(C)$~\eqref{eq:action-C} with respect to $C$, we find the implicit equation that relates $r$ and $C$ (in units where $\pi T = 1$)
\begin{equation}
    \frac{\sqrt{\pi} \, \Gamma(3/4) }{4 \Gamma(5/4)} \frac{C}{ (1 + C^2)^{3/4} } {}_2F_1 \! \left( \frac12 , \frac34 , \frac54 , \frac{1}{1+C^2} \right) = \frac{r}2 \, . \label{eq:L-C-zminus}
\end{equation}

The imaginary part of this equation must vanish, determining a contour in the complex $C$ plane shown in Figure~\ref{fig:contour-zminus}. All points in this contour are candidates to define contributing saddles, except for half of the points on the semicircle-like segments, which are not reachable via a controlled deformation of the original integration contour (the real $C$ line). At this point, $C$ stops being a generic momentum transfer rate and instead becomes the representative value selected by the saddle point approximation, which need not be real. The same applies to the next saddle.

The potential that follows from these solutions is
\begin{align}
    V^{-}(r) = \frac{\sqrt{\lambda} }{\pi z_{\rm max}^-} \Bigg[ - 1 + 
    \int_0^1 \frac{du}{u^2} \left(\sqrt{ \frac{1- (u z_{\rm max}^-)^4 }{1 -  u^4 } } - 1 \right)  \Bigg] \, , \label{eq:VLminus} 
\end{align}
where we have subtracted the $C$-independent constant
\begin{align}
    \int_0^\infty \frac{dz}{z^2} = \int_0^{z_{\rm max}} \frac{dz}{z^2} + \int_{z_{\rm max}}^\infty \frac{dz}{z^2} = \frac{1}{z_{\rm max} } \int_0^{1} \frac{du}{u^2} + \frac{1}{z_{\rm max} } \, . \nonumber
\end{align}
to compensate for the heavy quark masses, rendering $V(r)$ finite at all $r > 0$. We solve for $C(r)$ (and therefore $z_{\rm max}^-$) from Eq.~\eqref{eq:L-C-zminus} numerically. 

The saddles with $z_{\rm max} = z_{\rm max}^+$ have not received attention in the context of heavy quark-antiquark interactions. One might be tempted to discard them right away as the action~\eqref{eq:action-C} develops an imaginary part at all real $C$, implying exponential suppression in comparison to the previous saddle. This conclusion would be premature, as we are interested in fixed real $r$, rather than $C$, and we know~\cite{Albacete:2008dz} that the $z_{\rm max} = z_{\rm max}^-$ saddle develops an exponential suppression at large $r$. We will show that this suppression is larger than the one of the $z_{\rm max} = z_{\rm max}^+$ saddle above a certain separation. 

\begin{figure}
    \centering
    \includegraphics[width=0.98\linewidth]{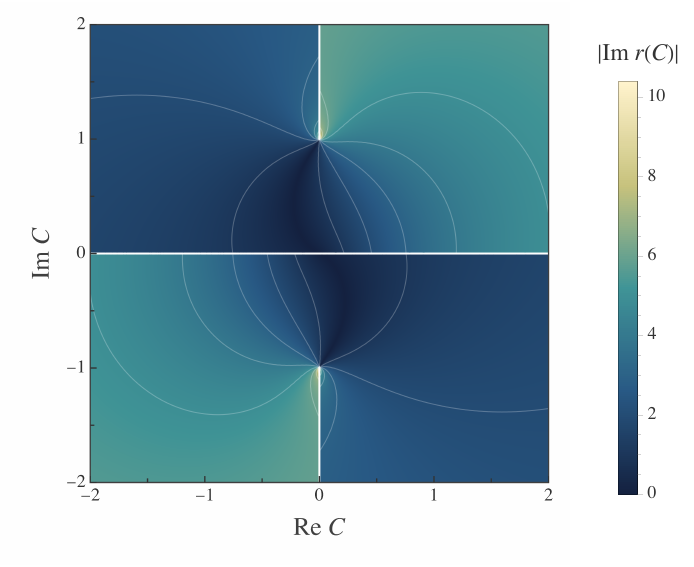}
     \caption{\label{fig:contour-zplus} Absolute value of the imaginary part of the l.h.s of~\eqref{eq:L-C-zplus}. The s-shaped black curve between $-i$ and $i$ defines the region where the imaginary part vanishes and define candidate saddle points at real spatial separation between the {{Wilson lines in the Wilson loop}}~\eqref{eq:amplitude-momentum}. The contours shown in white are a selected set of level contours for which the imaginary part of~\eqref{eq:L-C-zplus} is constant. }
\end{figure}

Extremizing the action~\eqref{eq:action-C} with respect to $C$ for $z_{\rm max} = z_{\rm max}^+$, we find
\begin{equation}
    \frac{r}{2} = \int_0^1 \frac{dz \, C z^2}{(1-z^4)(1-(1+C^2)z^4)} \, . \label{eq:L-C-second-saddle}
\end{equation}
The argument of the square root is negative if $z > z_{\rm max}^-$, so we must specify an integration contour that either goes slightly above or below this branch cut endpoint. This is determined by the integral over $x'$: in order to be able to deform the integration contour over $x'$ from the real line into a steepest descent contour, it is necessary to include a circular arc at $|x'| \to \infty$ that connects them, and that the contribution to the integral from this segment vanishes.\footnote{See~\cite{Scheihing-Hitschfeld:2026qli} for an example in the context of the holographic calculation of a soft function relevant for heavy quark fragmentation.} Thus, the contributing saddle to the $x'$ integral always features ${\rm Im}\{S\} > 0$, translating to an $i\epsilon$ prescription for the square root in the Nambu-Goto action. It follows that Eq.~\eqref{eq:L-C-second-saddle} should be
\begin{equation}
    \frac{r}{2} = \int_0^1 \frac{dz \, C z^2}{(1-z^4)(1-(1+C^2)z^4 - i\epsilon)} \, .
\end{equation}
Because the r.h.s. is complex for real $C$, to obtain a real $r$ we need to analytically continue this expression as a function of complex $C$.
This is \textit{not} obtained simply by evaluating this expression at a complex $C$, as the position of the branch cut endpoint will change as $C$ changes. Rather, the analytic continuation of this expression is defined by deforming the integration contour over $z$ (starting at $z=0$ and ending at $z = 1$) in such a way that changing the value of $C$ does not make the branch cut endpoint cross the integration contour. We find that real values of $r$ are obtained by taking ${\rm Im}\{z_{\rm max}^{-1}\} > 0$, so that
\begin{align}
    \frac{r}{2} = C \bigg[ 
    & \int_0^{1} \frac{dz \, z^2}{ \sqrt{  (1-z^4) (1- (z/z_{\rm max}^{-})^4 ) } } 
    \nonumber \\ 
    &+ 2  \int_1^{z_{\rm max}^- } \frac{dz \, z^2}{ \sqrt{  (1-z^4) (1- (z/z_{\rm max}^-)^4 ) } } \bigg] \, , \label{eq:L-C-zplus}
\end{align}
where the square roots are defined with a branch cut along the negative real axis of their argument.

\begin{figure*}
    \centering
    \includegraphics[width=0.49\linewidth]{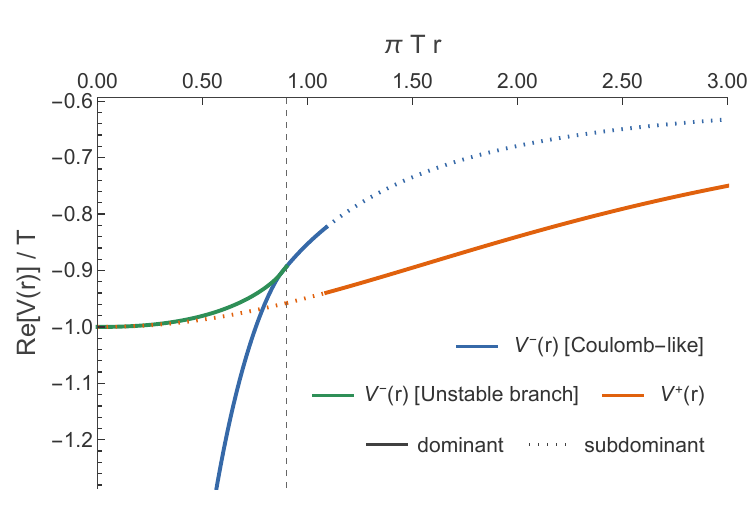}
    \includegraphics[width=0.49\linewidth]{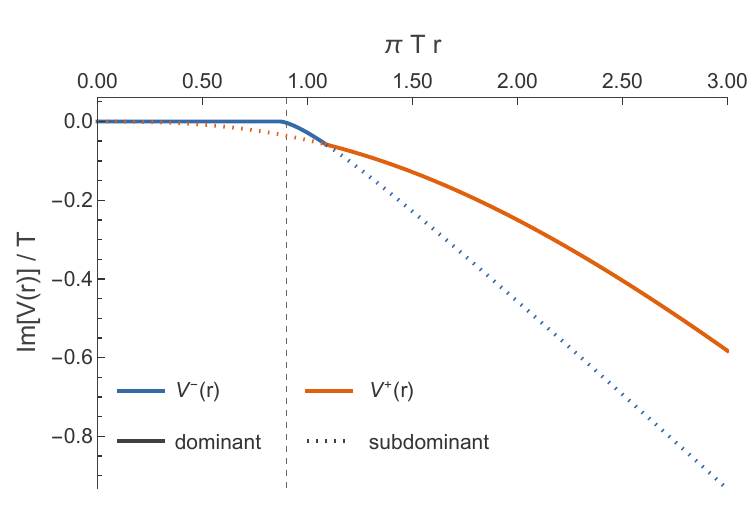}
    \caption{\label{fig:potential} Left panel: Real part of the potentials in~\eqref{eq:VLminus} and~\eqref{eq:VLplus}. Blue and green denote the stable and unstable saddles from $z_{\rm max} = z_{\rm max}^{-}$ at small distances. Orange denotes the contribution from the saddle with $z_{\rm max} = z_{\rm max}^+$. A transition occurs where we switch from $V^{-}$ to $V^{+}$, due to the exchange of dominance in their imaginary parts. Right panel: Imaginary part of the potentials in~\eqref{eq:VLminus} and~\eqref{eq:VLplus}. The imaginary part of $V^{-}(r)$ is zero at short distances before picking up a negative contribution starting at a finite distance. Slightly beyond this, its imaginary part becomes larger than that of $V^{+}(r)$ for which we transition saddles. In both panels, the vertical dashed line corresponds to the point where the contribution from $V^-$ starts developing an imaginary part, which is at a smaller separation than the exchange of dominance between the saddles.}
\end{figure*}

This implicit equation determines a contour in the complex $C$ plane shown in Figure~\ref{fig:contour-zplus}. The saddle point contribution to the potential that follows is 
\begin{align}
    &V^{+}(L) = 
    \nonumber \\ 
    & \frac{\sqrt{\lambda} }{\pi} \Bigg[ - 1+  \int_0^1 \frac{dz}{z^2} \left( \sqrt{\frac{1-z^4}{1-(z/z_{\rm max}^-)^4}} - 1 \right) \nonumber \\ 
    & \quad \quad + 2 (z_{\rm max}^- - 1) \int_0^{1} \frac{dt}{z(t)^2} \sqrt{\frac{1-z(t)^4}{1-(z(t)/z_{\rm max}^-)^4}} \Bigg] \, ,
    \label{eq:VLplus} 
\end{align}
where $z(t) = 1 + t (z_{\rm max}^- - 1)$.
We have subtracted the same infinite constant term as for the previous saddle. 

We plot the resulting contributions to the potential in Figure~\ref{fig:potential}. Each color corresponds to a specific segment in the contour plots in Figures~\ref{fig:contour-zminus} and~\ref{fig:contour-zplus}. The orange lines correspond to the level curve with ${\rm Im}\{r(C)\} = 0$ in the fourth quadrant of the complex plane in Figure~\ref{fig:contour-zplus}, where $r=0$ corresponds to the origin and $r \to \infty$ to $C = -i$. The corresponding curve on the second quadrant describes the point inverted $r \to - r$ configuration. The green curve corresponds to the straight segment along the real $C$ axis between the origin and the branching point along the positive real axis in Figure~\ref{fig:contour-zminus}; it is however unstable under perturbations~\cite{Avramis:2006nv,Friess:2006rk}. The vertical dashed lines mark the branching value of $r$, denoted $r^{*}$. The blue curve describes a Coulomb-type potential at short distances. Along this curve, the points between $r=0$ and $r^{*}$ correspond to the segment between $C \to \infty$ and the branching point along the positive real axis in Figure~\ref{fig:contour-zminus}. For larger $r$, the blue curve corresponds to the semicircle-like arc in the fourth quadrant of Figure~\ref{fig:contour-zminus}, starting from the branching point and ending at $C = -i$ (namely from  $r^{*}$ to $r = \infty$).

The dominant saddle in each region of $r$ is that for which the imaginary part is lesser in magnitude. At short distances up to the branching length $r^{*}$, the $V^{-}(r)$ saddle dominates. Slightly beyond this there is a finite distance $\overline{r} > r^{*}$ for which Im$(V^{-}(r))=\text{Im}(V^{+}(r))$ where the saddles exchange dominance, and from this point on the dominant saddle is that corresponding to $V^{+}(r)$.

A hard switch between the two contours would introduce an energy discontinuity in the potential. However, we must recall that the saddle point approximation is not exactly valid in the region of transition $r \approx \overline{r}$ (of width controlled by $1/\sqrt{\lambda}$). In this case the two saddles contribute equally 
and must be treated together with a determination of their $O(1)$ prefactors.

\textit{Analytic asymptotics and their interpretation.}
We now give the asymptotic behavior of both saddles at long distances, noting that the calculation of~\cite{Albacete:2008dz} corresponds to the saddle $z_{\rm max} = z_{\rm max}^-$. 
We then interpret these results in terms of the underlying string configurations.

For each saddle, we find that the real parts of the potential in the long distance regime behave as
\begin{equation}
\frac{1}{\sqrt{\lambda} T } \,\text{Re}(V^{\mp}) 
\underset{ r\to \infty }{\approx}
\begin{cases}
    -A  -\frac{AB}{(\pi T r)^{4}} & {\rm for} \,\, z_{\rm max} =  z_{\rm max}^-
    \\
    \noalign{\vskip5pt}
    -A-\frac{16AB}{(\pi T r)^{4}} & {\rm for} \,\,  z_{\rm max} =  z_{\rm max}^+
    \end{cases}    
    \label{eq:re-inf}
\end{equation}
and the imaginary parts as
\begin{equation}
\frac{1}{\sqrt{\lambda} T } \,\text{Im}(V^{\mp}) 
\underset{ r\to \infty }{\approx}
\begin{cases}
    -\frac{\pi T r}{2} + A & {\rm for} \,\, z_{\rm max} =  z_{\rm max}^-
    \\
    \noalign{\vskip5pt}
    -\frac{\pi T r}{2} + 2A & {\rm for} \,\,  z_{\rm max} =  z_{\rm max}^+
    \end{cases}    
\end{equation}
where $A = \sqrt{\pi}\,\Gamma(3/4)/\Gamma(1/4)$ and $B=\pi^4/32A^4$. Note that $V^-$ is always dominant at large distances because Im$(V^{+})-$Im$(V^{-})\to \sqrt{\lambda} T A$ as $r \to \infty$.

While the results may appear qualitatively similar in this regime, the physical interpretation of each saddle point configuration in terms of the underlying string dynamics is quite different: On the one hand, the configuration with $z_{\rm max} = z_{\rm max}^-$ may be thought of in terms of bound state physics, as it describes string configurations that reproduce the Coulomb potential at short distances and its analytic continuation. {{However, the one with $z_{\rm max} = z_{\rm max}^+ = (\pi T)^{-1}$, which spans all the values of the $z$ coordinate between the boundary $z = 0$ and the horizon, is identical to the string configuration that describes the propagation of a single heavy quark~\cite{Rajagopal:2025ukd} when the momentum flow $C$ is the same --- hence the Nambu-Goto action for each half of the string is the same as for a heavy quark in isolation.}}\footnote{This observation can be made even in the case with a nonzero relative velocity between the heavy quarks and the medium. While in this more general case $z_{\rm max}^+ < (\pi T)^{-1}$ is above the horizon, the action associated to the string configuration has the same imaginary part, and thus the same exponential suppression, that encodes the physics of energy loss for a single heavy quark.} 
Consistent with momentum conservation along the worldsheet, half of the surface has momentum flow $C$ going down and the other $-C$. The saddle point configuration at fixed $r$ is nonetheless new, because the total action is the sum of individual contributions whose imaginary parts add up, instead of canceling out as in~\cite{Rajagopal:2025ukd}. It encodes a resulting potential that quantitatively differs from the one in~\cite{Albacete:2008dz}, with a smaller medium-induced dissociation rate ${\rm Im}(V)$ and an increased screening of the interactions in ${\rm Re}(V)$, especially around $r \sim ({\rm few}) \times (\pi T)^{-1}$.

The interpretation of the long-distance behavior of the potential is subtle.
Indeed, the $1/r^4$ behavior that Ref.~\cite{Albacete:2008dz} observed as a consequence of the saddle that is connected by analytic continuation to the Coulomb-like potential at $r < r^*$ {{\emph{also} takes place for the family of configurations that describe energy loss of individual heavy quarks\footnote{Albeit with a quantitative difference of a factor of $16$.}, conditioned on describing a situation where there is no net momentum change from the initial heavy quark-antiquark state to their final state, 
only momentum \textit{exchange} between the heavy quarks.}} In short,
the family of strings that define the dominant saddle is a subclass of all the ones that describe open heavy quark propagation, where
$W_\Box$ as an observable projects the dynamics onto situations where the momentum change of the quark and the antiquark is correlated (see the End Matter for a detailed discussion). The correlation is nonetheless nontrivial, as the resulting saddle also encodes interference effects by summing the medium-modified time-evolution phases $e^{iS}$ at each momentum transfer. However, the underlying similarities with individual heavy quark propagation point to the fact that a full treatment of the dynamics of heavy quark-antiquark pairs at these separations requires considering more general final states than those captured by the rectangular Wilson loop~\eqref{eq:potential-schematic}, where a net momentum exchange between the pair and the medium may take place.

\textit{Conclusions.}
We have computed, directly from the real-time path integral {in AdS/CFT}, how a strongly coupled gauge-theory plasma screens and defines a dissociation rate for a pair of static color sources that enter this hot medium at some initial time and propagate for a time $t$. This computation in terms of a rectangular Wilson loop revealed a previously unnoticed saddle in the calculation of the potential, which changes its quantitative dissociation and screening properties relative to past calculations. Most importantly, however, it points to a different interpretation in terms of the underlying string dynamics: concretely, that above a certain critical separation, the dynamics starts to be 
driven by open heavy quark physics, even in a setup where the state is explicitly projected into color singlet configurations of the heavy quark-antiquark pair. In this way, enabled by the recent developments in~\cite{Rajagopal:2025ukd}, we have bridged together the strong coupling picture of the physics of heavy quark-antiquark bound states~\cite{Brandhuber:1998bs,Rey:1998bq,Liu:2006he,Liu:2006nn,Chernicoff:2006hi} and the physics of single heavy quarks~\cite{Herzog:2006gh,Gubser:2006bz,Casalderrey-Solana:2006fio,Gubser:2006nz,Casalderrey-Solana:2007ahi}, where everything is explicitly realized in terms of real-time QFT dynamics.

Going forward, there is a rich and interesting program ahead of us: namely, to non-perturbatively formulate the dynamics of heavy quark-antiquark pairs in terms of a family of Wilson loop expectation values that can describe both bound and open configurations simultaneously. Together with all of the developments in recent years from the point of view of open quantum systems~\cite{Brambilla:2021wkt,Miura:2022arv,Brambilla:2022ynh,Nijs:2023dbc,Nijs:2023dks,Scheihing-Hitschfeld:2022xqx,Scheihing-Hitschfeld:2023tuz,Binder:2021otw,Brambilla:2023hkw,Brambilla:2024tqg,Brambilla:2025sis,Brambilla:2025xnw,Brambilla:2026fxa,Hammou:2026ecw,Hammou:2026yqh,Daddi-Hammou:2025hdz,Delorme:2024rdo} and a renewed interest in rigorously understanding the fusion of line defects~\cite{Soderberg:2021kne,Rodriguez-Gomez:2022gbz,SoderbergRousu:2023zyj,Diatlyk:2024zkk,Kravchuk:2024qoh,Cuomo:2024psk,Albert:2026utu,Albert:2026fqj}, this is an exciting time to develop and put to use our sharpest theoretical tools with a view towards coming data from sPHENIX at RHIC and future LHC heavy-ion runs. 

\textit{Acknowledgments.}
We are grateful to Jean Du Plessis, Joshua Lin, Ian Moult, Krishna Rajagopal, Zhiquan Sun and Xiaojun Yao for helpful discussions. This work was supported in part by grant NSF PHY-2309135 to the Kavli Institute for Theoretical Physics (KITP).  
BSH is supported by grant 994312 from the Simons Foundation. The research of BSH has benefited from the Mitchel Postdoctoral Scholar Career Development Fund at KITP. This work was performed in part at the Aspen Center for Physics, which is supported by National Science Foundation grant PHY-2210452 and by a grant from the Simons Foundation (1161654, Troyer). E.C. acknowledges support from a graduate fellowship at KITP, where this work was initiated, and support from the Heising-Simons Foundation, the Simons Foundation, and grants no. NSF PHY-2309135 to the KITP. EC is supported by the DOE Early Career Award DE-SC0025581, the Sloan Foundation, and the Simons Collaboration on Confinement and QCD Strings.

\bibliography{main.bib}

\begin{thebibliography}{68}%
\makeatletter
\providecommand \@ifxundefined [1]{%
 \@ifx{#1\undefined}
}%
\providecommand \@ifnum [1]{%
 \ifnum #1\expandafter \@firstoftwo
 \else \expandafter \@secondoftwo
 \fi
}%
\providecommand \@ifx [1]{%
 \ifx #1\expandafter \@firstoftwo
 \else \expandafter \@secondoftwo
 \fi
}%
\providecommand \natexlab [1]{#1}%
\providecommand \enquote  [1]{``#1''}%
\providecommand \bibnamefont  [1]{#1}%
\providecommand \bibfnamefont [1]{#1}%
\providecommand \citenamefont [1]{#1}%
\providecommand \href@noop [0]{\@secondoftwo}%
\providecommand \href [0]{\begingroup \@sanitize@url \@href}%
\providecommand \@href[1]{\@@startlink{#1}\@@href}%
\providecommand \@@href[1]{\endgroup#1\@@endlink}%
\providecommand \@sanitize@url [0]{\catcode `\\12\catcode `\$12\catcode `\&12\catcode `\#12\catcode `\^12\catcode `\_12\catcode `\%12\relax}%
\providecommand \@@startlink[1]{}%
\providecommand \@@endlink[0]{}%
\providecommand \url  [0]{\begingroup\@sanitize@url \@url }%
\providecommand \@url [1]{\endgroup\@href {#1}{\urlprefix }}%
\providecommand \urlprefix  [0]{URL }%
\providecommand \Eprint [0]{\href }%
\providecommand \doibase [0]{http://dx.doi.org/}%
\providecommand \selectlanguage [0]{\@gobble}%
\providecommand \bibinfo  [0]{\@secondoftwo}%
\providecommand \bibfield  [0]{\@secondoftwo}%
\providecommand \translation [1]{[#1]}%
\providecommand \BibitemOpen [0]{}%
\providecommand \bibitemStop [0]{}%
\providecommand \bibitemNoStop [0]{.\EOS\space}%
\providecommand \EOS [0]{\spacefactor3000\relax}%
\providecommand \BibitemShut  [1]{\csname bibitem#1\endcsname}%
\let\auto@bib@innerbib\@empty
\bibitem [{\citenamefont {Tumasyan}\ \emph {et~al.}(2024)\citenamefont {Tumasyan} \emph {et~al.}}]{CMS:2023lfu}%
  \BibitemOpen
  \bibfield  {author} {\bibinfo {author} {\bibfnamefont {A.}~\bibnamefont {Tumasyan}} \emph {et~al.} (\bibinfo {collaboration} {CMS}),\ }\href {\doibase 10.1103/PhysRevLett.133.022302} {\bibfield  {journal} {\bibinfo  {journal} {Phys. Rev. Lett.}\ }\textbf {\bibinfo {volume} {133}},\ \bibinfo {pages} {022302} (\bibinfo {year} {2024})},\ \Eprint {http://arxiv.org/abs/2303.17026} {arXiv:2303.17026 [hep-ex]} \BibitemShut {NoStop}%
\bibitem [{\citenamefont {Aaij}\ \emph {et~al.}(2025)\citenamefont {Aaij} \emph {et~al.}}]{LHCb:2024hrk}%
  \BibitemOpen
  \bibfield  {author} {\bibinfo {author} {\bibfnamefont {R.}~\bibnamefont {Aaij}} \emph {et~al.} (\bibinfo {collaboration} {LHCb}),\ }\href {\doibase 10.1007/JHEP07(2025)235} {\bibfield  {journal} {\bibinfo  {journal} {JHEP}\ }\textbf {\bibinfo {volume} {07}},\ \bibinfo {pages} {235} (\bibinfo {year} {2025})},\ \Eprint {http://arxiv.org/abs/2411.05669} {arXiv:2411.05669 [nucl-ex]} \BibitemShut {NoStop}%
\bibitem [{\citenamefont {Acharya}\ \emph {et~al.}(2024)\citenamefont {Acharya} \emph {et~al.}}]{ALICE:2023hou}%
  \BibitemOpen
  \bibfield  {author} {\bibinfo {author} {\bibfnamefont {S.}~\bibnamefont {Acharya}} \emph {et~al.} (\bibinfo {collaboration} {ALICE}),\ }\href {\doibase 10.1007/JHEP02(2024)066} {\bibfield  {journal} {\bibinfo  {journal} {JHEP}\ }\textbf {\bibinfo {volume} {02}},\ \bibinfo {pages} {066} (\bibinfo {year} {2024})},\ \Eprint {http://arxiv.org/abs/2308.16125} {arXiv:2308.16125 [nucl-ex]} \BibitemShut {NoStop}%
\bibitem [{\citenamefont {Aboona}\ \emph {et~al.}(2026)\citenamefont {Aboona} \emph {et~al.}}]{STAR:2025imj}%
  \BibitemOpen
  \bibfield  {author} {\bibinfo {author} {\bibfnamefont {B.}~\bibnamefont {Aboona}} \emph {et~al.} (\bibinfo {collaboration} {STAR}),\ }\href {\doibase 10.1103/ghzh-kv8z} {\bibfield  {journal} {\bibinfo  {journal} {Phys. Rev. Lett.}\ }\textbf {\bibinfo {volume} {136}},\ \bibinfo {pages} {122302} (\bibinfo {year} {2026})},\ \Eprint {http://arxiv.org/abs/2509.12842} {arXiv:2509.12842 [nucl-ex]} \BibitemShut {NoStop}%
\bibitem [{\citenamefont {Thews}\ \emph {et~al.}(2001)\citenamefont {Thews}, \citenamefont {Schroedter},\ and\ \citenamefont {Rafelski}}]{Thews:2000rj}%
  \BibitemOpen
  \bibfield  {author} {\bibinfo {author} {\bibfnamefont {R.~L.}\ \bibnamefont {Thews}}, \bibinfo {author} {\bibfnamefont {M.}~\bibnamefont {Schroedter}}, \ and\ \bibinfo {author} {\bibfnamefont {J.}~\bibnamefont {Rafelski}},\ }\href {\doibase 10.1103/PhysRevC.63.054905} {\bibfield  {journal} {\bibinfo  {journal} {Phys. Rev. C}\ }\textbf {\bibinfo {volume} {63}},\ \bibinfo {pages} {054905} (\bibinfo {year} {2001})},\ \Eprint {http://arxiv.org/abs/hep-ph/0007323} {arXiv:hep-ph/0007323} \BibitemShut {NoStop}%
\bibitem [{\citenamefont {Andronic}\ \emph {et~al.}(2007)\citenamefont {Andronic}, \citenamefont {Braun-Munzinger}, \citenamefont {Redlich},\ and\ \citenamefont {Stachel}}]{Andronic:2007bi}%
  \BibitemOpen
  \bibfield  {author} {\bibinfo {author} {\bibfnamefont {A.}~\bibnamefont {Andronic}}, \bibinfo {author} {\bibfnamefont {P.}~\bibnamefont {Braun-Munzinger}}, \bibinfo {author} {\bibfnamefont {K.}~\bibnamefont {Redlich}}, \ and\ \bibinfo {author} {\bibfnamefont {J.}~\bibnamefont {Stachel}},\ }\href {\doibase 10.1016/j.physletb.2007.07.036} {\bibfield  {journal} {\bibinfo  {journal} {Phys. Lett. B}\ }\textbf {\bibinfo {volume} {652}},\ \bibinfo {pages} {259} (\bibinfo {year} {2007})},\ \Eprint {http://arxiv.org/abs/nucl-th/0701079} {arXiv:nucl-th/0701079} \BibitemShut {NoStop}%
\bibitem [{\citenamefont {Rothkopf}(2020)}]{Rothkopf:2019ipj}%
  \BibitemOpen
  \bibfield  {author} {\bibinfo {author} {\bibfnamefont {A.}~\bibnamefont {Rothkopf}},\ }\href {\doibase 10.1016/j.physrep.2020.02.006} {\bibfield  {journal} {\bibinfo  {journal} {Phys. Rept.}\ }\textbf {\bibinfo {volume} {858}},\ \bibinfo {pages} {1} (\bibinfo {year} {2020})},\ \Eprint {http://arxiv.org/abs/1912.02253} {arXiv:1912.02253 [hep-ph]} \BibitemShut {NoStop}%
\bibitem [{\citenamefont {Akamatsu}(2022)}]{Akamatsu:2020ypb}%
  \BibitemOpen
  \bibfield  {author} {\bibinfo {author} {\bibfnamefont {Y.}~\bibnamefont {Akamatsu}},\ }\href {\doibase 10.1016/j.ppnp.2021.103932} {\bibfield  {journal} {\bibinfo  {journal} {Prog. Part. Nucl. Phys.}\ }\textbf {\bibinfo {volume} {123}},\ \bibinfo {pages} {103932} (\bibinfo {year} {2022})},\ \Eprint {http://arxiv.org/abs/2009.10559} {arXiv:2009.10559 [nucl-th]} \BibitemShut {NoStop}%
\bibitem [{\citenamefont {Sharma}(2021)}]{Sharma:2021vvu}%
  \BibitemOpen
  \bibfield  {author} {\bibinfo {author} {\bibfnamefont {R.}~\bibnamefont {Sharma}},\ }\href {\doibase 10.1140/epjs/s11734-021-00025-z} {\bibfield  {journal} {\bibinfo  {journal} {Eur. Phys. J. ST}\ }\textbf {\bibinfo {volume} {230}},\ \bibinfo {pages} {697} (\bibinfo {year} {2021})},\ \Eprint {http://arxiv.org/abs/2101.04268} {arXiv:2101.04268 [hep-ph]} \BibitemShut {NoStop}%
\bibitem [{\citenamefont {Yao}(2021)}]{Yao:2021lus}%
  \BibitemOpen
  \bibfield  {author} {\bibinfo {author} {\bibfnamefont {X.}~\bibnamefont {Yao}},\ }\href {\doibase 10.1142/S0217751X21300106} {\bibfield  {journal} {\bibinfo  {journal} {Int. J. Mod. Phys. A}\ }\textbf {\bibinfo {volume} {36}},\ \bibinfo {pages} {2130010} (\bibinfo {year} {2021})},\ \Eprint {http://arxiv.org/abs/2102.01736} {arXiv:2102.01736 [hep-ph]} \BibitemShut {NoStop}%
\bibitem [{\citenamefont {Andronic}\ \emph {et~al.}(2024)\citenamefont {Andronic} \emph {et~al.}}]{Andronic:2024oxz}%
  \BibitemOpen
  \bibfield  {author} {\bibinfo {author} {\bibfnamefont {A.}~\bibnamefont {Andronic}} \emph {et~al.},\ }\href {\doibase 10.1140/epja/s10050-024-01306-6} {\bibfield  {journal} {\bibinfo  {journal} {Eur. Phys. J. A}\ }\textbf {\bibinfo {volume} {60}},\ \bibinfo {pages} {88} (\bibinfo {year} {2024})},\ \Eprint {http://arxiv.org/abs/2402.04366} {arXiv:2402.04366 [nucl-th]} \BibitemShut {NoStop}%
\bibitem [{\citenamefont {Wilson}(1974)}]{Wilson:1974sk}%
  \BibitemOpen
  \bibfield  {author} {\bibinfo {author} {\bibfnamefont {K.~G.}\ \bibnamefont {Wilson}},\ }\href {\doibase 10.1103/PhysRevD.10.2445} {\bibfield  {journal} {\bibinfo  {journal} {Phys. Rev. D}\ }\textbf {\bibinfo {volume} {10}},\ \bibinfo {pages} {2445} (\bibinfo {year} {1974})}\BibitemShut {NoStop}%
\bibitem [{\citenamefont {Laine}\ \emph {et~al.}(2007)\citenamefont {Laine}, \citenamefont {Philipsen}, \citenamefont {Romatschke},\ and\ \citenamefont {Tassler}}]{Laine:2006ns}%
  \BibitemOpen
  \bibfield  {author} {\bibinfo {author} {\bibfnamefont {M.}~\bibnamefont {Laine}}, \bibinfo {author} {\bibfnamefont {O.}~\bibnamefont {Philipsen}}, \bibinfo {author} {\bibfnamefont {P.}~\bibnamefont {Romatschke}}, \ and\ \bibinfo {author} {\bibfnamefont {M.}~\bibnamefont {Tassler}},\ }\href {\doibase 10.1088/1126-6708/2007/03/054} {\bibfield  {journal} {\bibinfo  {journal} {JHEP}\ }\textbf {\bibinfo {volume} {03}},\ \bibinfo {pages} {054} (\bibinfo {year} {2007})},\ \Eprint {http://arxiv.org/abs/hep-ph/0611300} {arXiv:hep-ph/0611300} \BibitemShut {NoStop}%
\bibitem [{\citenamefont {Beraudo}\ \emph {et~al.}(2008)\citenamefont {Beraudo}, \citenamefont {Blaizot},\ and\ \citenamefont {Ratti}}]{Beraudo:2007ky}%
  \BibitemOpen
  \bibfield  {author} {\bibinfo {author} {\bibfnamefont {A.}~\bibnamefont {Beraudo}}, \bibinfo {author} {\bibfnamefont {J.~P.}\ \bibnamefont {Blaizot}}, \ and\ \bibinfo {author} {\bibfnamefont {C.}~\bibnamefont {Ratti}},\ }\href {\doibase 10.1016/j.nuclphysa.2008.03.001} {\bibfield  {journal} {\bibinfo  {journal} {Nucl. Phys. A}\ }\textbf {\bibinfo {volume} {806}},\ \bibinfo {pages} {312} (\bibinfo {year} {2008})},\ \Eprint {http://arxiv.org/abs/0712.4394} {arXiv:0712.4394 [nucl-th]} \BibitemShut {NoStop}%
\bibitem [{\citenamefont {Brambilla}\ \emph {et~al.}(2008)\citenamefont {Brambilla}, \citenamefont {Ghiglieri}, \citenamefont {Vairo},\ and\ \citenamefont {Petreczky}}]{Brambilla:2008cx}%
  \BibitemOpen
  \bibfield  {author} {\bibinfo {author} {\bibfnamefont {N.}~\bibnamefont {Brambilla}}, \bibinfo {author} {\bibfnamefont {J.}~\bibnamefont {Ghiglieri}}, \bibinfo {author} {\bibfnamefont {A.}~\bibnamefont {Vairo}}, \ and\ \bibinfo {author} {\bibfnamefont {P.}~\bibnamefont {Petreczky}},\ }\href {\doibase 10.1103/PhysRevD.78.014017} {\bibfield  {journal} {\bibinfo  {journal} {Phys. Rev. D}\ }\textbf {\bibinfo {volume} {78}},\ \bibinfo {pages} {014017} (\bibinfo {year} {2008})},\ \Eprint {http://arxiv.org/abs/0804.0993} {arXiv:0804.0993 [hep-ph]} \BibitemShut {NoStop}%
\bibitem [{\citenamefont {Albacete}\ \emph {et~al.}(2008)\citenamefont {Albacete}, \citenamefont {Kovchegov},\ and\ \citenamefont {Taliotis}}]{Albacete:2008dz}%
  \BibitemOpen
  \bibfield  {author} {\bibinfo {author} {\bibfnamefont {J.~L.}\ \bibnamefont {Albacete}}, \bibinfo {author} {\bibfnamefont {Y.~V.}\ \bibnamefont {Kovchegov}}, \ and\ \bibinfo {author} {\bibfnamefont {A.}~\bibnamefont {Taliotis}},\ }\href {\doibase 10.1103/PhysRevD.78.115007} {\bibfield  {journal} {\bibinfo  {journal} {Phys. Rev. D}\ }\textbf {\bibinfo {volume} {78}},\ \bibinfo {pages} {115007} (\bibinfo {year} {2008})},\ \Eprint {http://arxiv.org/abs/0807.4747} {arXiv:0807.4747 [hep-th]} \BibitemShut {NoStop}%
\bibitem [{\citenamefont {Hayata}\ \emph {et~al.}(2013)\citenamefont {Hayata}, \citenamefont {Nawa},\ and\ \citenamefont {Hatsuda}}]{Hayata:2012rw}%
  \BibitemOpen
  \bibfield  {author} {\bibinfo {author} {\bibfnamefont {T.}~\bibnamefont {Hayata}}, \bibinfo {author} {\bibfnamefont {K.}~\bibnamefont {Nawa}}, \ and\ \bibinfo {author} {\bibfnamefont {T.}~\bibnamefont {Hatsuda}},\ }\href {\doibase 10.1103/PhysRevD.87.101901} {\bibfield  {journal} {\bibinfo  {journal} {Phys. Rev. D}\ }\textbf {\bibinfo {volume} {87}},\ \bibinfo {pages} {101901} (\bibinfo {year} {2013})},\ \Eprint {http://arxiv.org/abs/1211.4942} {arXiv:1211.4942 [hep-ph]} \BibitemShut {NoStop}%
\bibitem [{\citenamefont {Noronha}\ and\ \citenamefont {Dumitru}(2009)}]{Noronha:2009da}%
  \BibitemOpen
  \bibfield  {author} {\bibinfo {author} {\bibfnamefont {J.}~\bibnamefont {Noronha}}\ and\ \bibinfo {author} {\bibfnamefont {A.}~\bibnamefont {Dumitru}},\ }\href {\doibase 10.1103/PhysRevLett.103.152304} {\bibfield  {journal} {\bibinfo  {journal} {Phys. Rev. Lett.}\ }\textbf {\bibinfo {volume} {103}},\ \bibinfo {pages} {152304} (\bibinfo {year} {2009})},\ \Eprint {http://arxiv.org/abs/0907.3062} {arXiv:0907.3062 [hep-ph]} \BibitemShut {NoStop}%
\bibitem [{\citenamefont {Bitaghsir~Fadafan}\ \emph {et~al.}(2013)\citenamefont {Bitaghsir~Fadafan}, \citenamefont {Giataganas},\ and\ \citenamefont {Soltanpanahi}}]{BitaghsirFadafan:2013vrf}%
  \BibitemOpen
  \bibfield  {author} {\bibinfo {author} {\bibfnamefont {K.}~\bibnamefont {Bitaghsir~Fadafan}}, \bibinfo {author} {\bibfnamefont {D.}~\bibnamefont {Giataganas}}, \ and\ \bibinfo {author} {\bibfnamefont {H.}~\bibnamefont {Soltanpanahi}},\ }\href {\doibase 10.1007/JHEP11(2013)107} {\bibfield  {journal} {\bibinfo  {journal} {JHEP}\ }\textbf {\bibinfo {volume} {11}},\ \bibinfo {pages} {107} (\bibinfo {year} {2013})},\ \Eprint {http://arxiv.org/abs/1306.2929} {arXiv:1306.2929 [hep-th]} \BibitemShut {NoStop}%
\bibitem [{\citenamefont {Finazzo}\ and\ \citenamefont {Noronha}(2013)}]{Finazzo:2013rqy}%
  \BibitemOpen
  \bibfield  {author} {\bibinfo {author} {\bibfnamefont {S.~I.}\ \bibnamefont {Finazzo}}\ and\ \bibinfo {author} {\bibfnamefont {J.}~\bibnamefont {Noronha}},\ }\href {\doibase 10.1007/JHEP11(2013)042} {\bibfield  {journal} {\bibinfo  {journal} {JHEP}\ }\textbf {\bibinfo {volume} {11}},\ \bibinfo {pages} {042} (\bibinfo {year} {2013})},\ \Eprint {http://arxiv.org/abs/1306.2613} {arXiv:1306.2613 [hep-ph]} \BibitemShut {NoStop}%
\bibitem [{\citenamefont {Maldacena}(1998{\natexlab{a}})}]{Maldacena:1997re}%
  \BibitemOpen
  \bibfield  {author} {\bibinfo {author} {\bibfnamefont {J.~M.}\ \bibnamefont {Maldacena}},\ }\href {\doibase 10.4310/ATMP.1998.v2.n2.a1} {\bibfield  {journal} {\bibinfo  {journal} {Adv. Theor. Math. Phys.}\ }\textbf {\bibinfo {volume} {2}},\ \bibinfo {pages} {231} (\bibinfo {year} {1998}{\natexlab{a}})},\ \Eprint {http://arxiv.org/abs/hep-th/9711200} {arXiv:hep-th/9711200} \BibitemShut {NoStop}%
\bibitem [{\citenamefont {Maldacena}(1998{\natexlab{b}})}]{Maldacena:1998im}%
  \BibitemOpen
  \bibfield  {author} {\bibinfo {author} {\bibfnamefont {J.~M.}\ \bibnamefont {Maldacena}},\ }\href {\doibase 10.1103/PhysRevLett.80.4859} {\bibfield  {journal} {\bibinfo  {journal} {Phys. Rev. Lett.}\ }\textbf {\bibinfo {volume} {80}},\ \bibinfo {pages} {4859} (\bibinfo {year} {1998}{\natexlab{b}})},\ \Eprint {http://arxiv.org/abs/hep-th/9803002} {arXiv:hep-th/9803002} \BibitemShut {NoStop}%
\bibitem [{\citenamefont {Witten}(1998)}]{Witten:1998qj}%
  \BibitemOpen
  \bibfield  {author} {\bibinfo {author} {\bibfnamefont {E.}~\bibnamefont {Witten}},\ }\href {\doibase 10.4310/ATMP.1998.v2.n2.a2} {\bibfield  {journal} {\bibinfo  {journal} {Adv. Theor. Math. Phys.}\ }\textbf {\bibinfo {volume} {2}},\ \bibinfo {pages} {253} (\bibinfo {year} {1998})},\ \Eprint {http://arxiv.org/abs/hep-th/9802150} {arXiv:hep-th/9802150} \BibitemShut {NoStop}%
\bibitem [{\citenamefont {Rey}\ and\ \citenamefont {Yee}(2001)}]{Rey:1998ik}%
  \BibitemOpen
  \bibfield  {author} {\bibinfo {author} {\bibfnamefont {S.-J.}\ \bibnamefont {Rey}}\ and\ \bibinfo {author} {\bibfnamefont {J.-T.}\ \bibnamefont {Yee}},\ }\href {\doibase 10.1007/s100520100799} {\bibfield  {journal} {\bibinfo  {journal} {Eur. Phys. J. C}\ }\textbf {\bibinfo {volume} {22}},\ \bibinfo {pages} {379} (\bibinfo {year} {2001})},\ \Eprint {http://arxiv.org/abs/hep-th/9803001} {arXiv:hep-th/9803001} \BibitemShut {NoStop}%
\bibitem [{\citenamefont {Drukker}\ \emph {et~al.}(1999)\citenamefont {Drukker}, \citenamefont {Gross},\ and\ \citenamefont {Ooguri}}]{Drukker:1999zq}%
  \BibitemOpen
  \bibfield  {author} {\bibinfo {author} {\bibfnamefont {N.}~\bibnamefont {Drukker}}, \bibinfo {author} {\bibfnamefont {D.~J.}\ \bibnamefont {Gross}}, \ and\ \bibinfo {author} {\bibfnamefont {H.}~\bibnamefont {Ooguri}},\ }\href {\doibase 10.1103/PhysRevD.60.125006} {\bibfield  {journal} {\bibinfo  {journal} {Phys. Rev. D}\ }\textbf {\bibinfo {volume} {60}},\ \bibinfo {pages} {125006} (\bibinfo {year} {1999})},\ \Eprint {http://arxiv.org/abs/hep-th/9904191} {arXiv:hep-th/9904191} \BibitemShut {NoStop}%
\bibitem [{\citenamefont {Rajagopal}\ \emph {et~al.}(2025)\citenamefont {Rajagopal}, \citenamefont {Scheihing-Hitschfeld},\ and\ \citenamefont {Wiedemann}}]{Rajagopal:2025ukd}%
  \BibitemOpen
  \bibfield  {author} {\bibinfo {author} {\bibfnamefont {K.}~\bibnamefont {Rajagopal}}, \bibinfo {author} {\bibfnamefont {B.}~\bibnamefont {Scheihing-Hitschfeld}}, \ and\ \bibinfo {author} {\bibfnamefont {U.~A.}\ \bibnamefont {Wiedemann}},\ }\href {\doibase 10.1007/JHEP07(2025)013} {\bibfield  {journal} {\bibinfo  {journal} {JHEP}\ }\textbf {\bibinfo {volume} {07}},\ \bibinfo {pages} {013} (\bibinfo {year} {2025})},\ \Eprint {http://arxiv.org/abs/2501.06289} {arXiv:2501.06289 [hep-ph]} \BibitemShut {NoStop}%
\bibitem [{\citenamefont {Georgi}(1990)}]{Georgi:1990um}%
  \BibitemOpen
  \bibfield  {author} {\bibinfo {author} {\bibfnamefont {H.}~\bibnamefont {Georgi}},\ }\href {\doibase 10.1016/0370-2693(90)91128-X} {\bibfield  {journal} {\bibinfo  {journal} {Phys. Lett. B}\ }\textbf {\bibinfo {volume} {240}},\ \bibinfo {pages} {447} (\bibinfo {year} {1990})}\BibitemShut {NoStop}%
\bibitem [{\citenamefont {Brandhuber}\ \emph {et~al.}(1998)\citenamefont {Brandhuber}, \citenamefont {Itzhaki}, \citenamefont {Sonnenschein},\ and\ \citenamefont {Yankielowicz}}]{Brandhuber:1998bs}%
  \BibitemOpen
  \bibfield  {author} {\bibinfo {author} {\bibfnamefont {A.}~\bibnamefont {Brandhuber}}, \bibinfo {author} {\bibfnamefont {N.}~\bibnamefont {Itzhaki}}, \bibinfo {author} {\bibfnamefont {J.}~\bibnamefont {Sonnenschein}}, \ and\ \bibinfo {author} {\bibfnamefont {S.}~\bibnamefont {Yankielowicz}},\ }\href {\doibase 10.1016/S0370-2693(98)00730-8} {\bibfield  {journal} {\bibinfo  {journal} {Phys. Lett. B}\ }\textbf {\bibinfo {volume} {434}},\ \bibinfo {pages} {36} (\bibinfo {year} {1998})},\ \Eprint {http://arxiv.org/abs/hep-th/9803137} {arXiv:hep-th/9803137} \BibitemShut {NoStop}%
\bibitem [{\citenamefont {Rey}\ \emph {et~al.}(1998)\citenamefont {Rey}, \citenamefont {Theisen},\ and\ \citenamefont {Yee}}]{Rey:1998bq}%
  \BibitemOpen
  \bibfield  {author} {\bibinfo {author} {\bibfnamefont {S.-J.}\ \bibnamefont {Rey}}, \bibinfo {author} {\bibfnamefont {S.}~\bibnamefont {Theisen}}, \ and\ \bibinfo {author} {\bibfnamefont {J.-T.}\ \bibnamefont {Yee}},\ }\href {\doibase 10.1016/S0550-3213(98)00471-4} {\bibfield  {journal} {\bibinfo  {journal} {Nucl. Phys. B}\ }\textbf {\bibinfo {volume} {527}},\ \bibinfo {pages} {171} (\bibinfo {year} {1998})},\ \Eprint {http://arxiv.org/abs/hep-th/9803135} {arXiv:hep-th/9803135} \BibitemShut {NoStop}%
\bibitem [{\citenamefont {Bak}\ \emph {et~al.}(2007)\citenamefont {Bak}, \citenamefont {Karch},\ and\ \citenamefont {Yaffe}}]{Bak:2007fk}%
  \BibitemOpen
  \bibfield  {author} {\bibinfo {author} {\bibfnamefont {D.}~\bibnamefont {Bak}}, \bibinfo {author} {\bibfnamefont {A.}~\bibnamefont {Karch}}, \ and\ \bibinfo {author} {\bibfnamefont {L.~G.}\ \bibnamefont {Yaffe}},\ }\href {\doibase 10.1088/1126-6708/2007/08/049} {\bibfield  {journal} {\bibinfo  {journal} {JHEP}\ }\textbf {\bibinfo {volume} {08}},\ \bibinfo {pages} {049} (\bibinfo {year} {2007})},\ \Eprint {http://arxiv.org/abs/0705.0994} {arXiv:0705.0994 [hep-th]} \BibitemShut {NoStop}%
\bibitem [{\citenamefont {Scheihing-Hitschfeld}\ and\ \citenamefont {Sun}(2026)}]{Scheihing-Hitschfeld:2026qli}%
  \BibitemOpen
  \bibfield  {author} {\bibinfo {author} {\bibfnamefont {B.}~\bibnamefont {Scheihing-Hitschfeld}}\ and\ \bibinfo {author} {\bibfnamefont {Z.}~\bibnamefont {Sun}},\ }\href@noop {} {\  (\bibinfo {year} {2026})},\ \Eprint {http://arxiv.org/abs/2608.10083} {arXiv:2608.10083 [hep-ph]} \BibitemShut {NoStop}%
\bibitem [{\citenamefont {Avramis}\ \emph {et~al.}(2007)\citenamefont {Avramis}, \citenamefont {Sfetsos},\ and\ \citenamefont {Siampos}}]{Avramis:2006nv}%
  \BibitemOpen
  \bibfield  {author} {\bibinfo {author} {\bibfnamefont {S.~D.}\ \bibnamefont {Avramis}}, \bibinfo {author} {\bibfnamefont {K.}~\bibnamefont {Sfetsos}}, \ and\ \bibinfo {author} {\bibfnamefont {K.}~\bibnamefont {Siampos}},\ }\href {\doibase 10.1016/j.nuclphysb.2007.01.026} {\bibfield  {journal} {\bibinfo  {journal} {Nucl. Phys. B}\ }\textbf {\bibinfo {volume} {769}},\ \bibinfo {pages} {44} (\bibinfo {year} {2007})},\ \Eprint {http://arxiv.org/abs/hep-th/0612139} {arXiv:hep-th/0612139} \BibitemShut {NoStop}%
\bibitem [{\citenamefont {Friess}\ \emph {et~al.}(2007)\citenamefont {Friess}, \citenamefont {Gubser}, \citenamefont {Michalogiorgakis},\ and\ \citenamefont {Pufu}}]{Friess:2006rk}%
  \BibitemOpen
  \bibfield  {author} {\bibinfo {author} {\bibfnamefont {J.~J.}\ \bibnamefont {Friess}}, \bibinfo {author} {\bibfnamefont {S.~S.}\ \bibnamefont {Gubser}}, \bibinfo {author} {\bibfnamefont {G.}~\bibnamefont {Michalogiorgakis}}, \ and\ \bibinfo {author} {\bibfnamefont {S.~S.}\ \bibnamefont {Pufu}},\ }\href {\doibase 10.1088/1126-6708/2007/04/079} {\bibfield  {journal} {\bibinfo  {journal} {JHEP}\ }\textbf {\bibinfo {volume} {04}},\ \bibinfo {pages} {079} (\bibinfo {year} {2007})},\ \Eprint {http://arxiv.org/abs/hep-th/0609137} {arXiv:hep-th/0609137} \BibitemShut {NoStop}%
\bibitem [{\citenamefont {Liu}\ \emph {et~al.}(2007{\natexlab{a}})\citenamefont {Liu}, \citenamefont {Rajagopal},\ and\ \citenamefont {Wiedemann}}]{Liu:2006he}%
  \BibitemOpen
  \bibfield  {author} {\bibinfo {author} {\bibfnamefont {H.}~\bibnamefont {Liu}}, \bibinfo {author} {\bibfnamefont {K.}~\bibnamefont {Rajagopal}}, \ and\ \bibinfo {author} {\bibfnamefont {U.~A.}\ \bibnamefont {Wiedemann}},\ }\href {\doibase 10.1088/1126-6708/2007/03/066} {\bibfield  {journal} {\bibinfo  {journal} {JHEP}\ }\textbf {\bibinfo {volume} {03}},\ \bibinfo {pages} {066} (\bibinfo {year} {2007}{\natexlab{a}})},\ \Eprint {http://arxiv.org/abs/hep-ph/0612168} {arXiv:hep-ph/0612168} \BibitemShut {NoStop}%
\bibitem [{\citenamefont {Liu}\ \emph {et~al.}(2007{\natexlab{b}})\citenamefont {Liu}, \citenamefont {Rajagopal},\ and\ \citenamefont {Wiedemann}}]{Liu:2006nn}%
  \BibitemOpen
  \bibfield  {author} {\bibinfo {author} {\bibfnamefont {H.}~\bibnamefont {Liu}}, \bibinfo {author} {\bibfnamefont {K.}~\bibnamefont {Rajagopal}}, \ and\ \bibinfo {author} {\bibfnamefont {U.~A.}\ \bibnamefont {Wiedemann}},\ }\href {\doibase 10.1103/PhysRevLett.98.182301} {\bibfield  {journal} {\bibinfo  {journal} {Phys. Rev. Lett.}\ }\textbf {\bibinfo {volume} {98}},\ \bibinfo {pages} {182301} (\bibinfo {year} {2007}{\natexlab{b}})},\ \Eprint {http://arxiv.org/abs/hep-ph/0607062} {arXiv:hep-ph/0607062} \BibitemShut {NoStop}%
\bibitem [{\citenamefont {Chernicoff}\ \emph {et~al.}(2006)\citenamefont {Chernicoff}, \citenamefont {Garcia},\ and\ \citenamefont {Guijosa}}]{Chernicoff:2006hi}%
  \BibitemOpen
  \bibfield  {author} {\bibinfo {author} {\bibfnamefont {M.}~\bibnamefont {Chernicoff}}, \bibinfo {author} {\bibfnamefont {J.~A.}\ \bibnamefont {Garcia}}, \ and\ \bibinfo {author} {\bibfnamefont {A.}~\bibnamefont {Guijosa}},\ }\href {\doibase 10.1088/1126-6708/2006/09/068} {\bibfield  {journal} {\bibinfo  {journal} {JHEP}\ }\textbf {\bibinfo {volume} {09}},\ \bibinfo {pages} {068} (\bibinfo {year} {2006})},\ \Eprint {http://arxiv.org/abs/hep-th/0607089} {arXiv:hep-th/0607089} \BibitemShut {NoStop}%
\bibitem [{\citenamefont {Herzog}\ \emph {et~al.}(2006)\citenamefont {Herzog}, \citenamefont {Karch}, \citenamefont {Kovtun}, \citenamefont {Kozcaz},\ and\ \citenamefont {Yaffe}}]{Herzog:2006gh}%
  \BibitemOpen
  \bibfield  {author} {\bibinfo {author} {\bibfnamefont {C.~P.}\ \bibnamefont {Herzog}}, \bibinfo {author} {\bibfnamefont {A.}~\bibnamefont {Karch}}, \bibinfo {author} {\bibfnamefont {P.}~\bibnamefont {Kovtun}}, \bibinfo {author} {\bibfnamefont {C.}~\bibnamefont {Kozcaz}}, \ and\ \bibinfo {author} {\bibfnamefont {L.~G.}\ \bibnamefont {Yaffe}},\ }\href {\doibase 10.1088/1126-6708/2006/07/013} {\bibfield  {journal} {\bibinfo  {journal} {JHEP}\ }\textbf {\bibinfo {volume} {07}},\ \bibinfo {pages} {013} (\bibinfo {year} {2006})},\ \Eprint {http://arxiv.org/abs/hep-th/0605158} {arXiv:hep-th/0605158} \BibitemShut {NoStop}%
\bibitem [{\citenamefont {Gubser}(2006)}]{Gubser:2006bz}%
  \BibitemOpen
  \bibfield  {author} {\bibinfo {author} {\bibfnamefont {S.~S.}\ \bibnamefont {Gubser}},\ }\href {\doibase 10.1103/PhysRevD.74.126005} {\bibfield  {journal} {\bibinfo  {journal} {Phys. Rev. D}\ }\textbf {\bibinfo {volume} {74}},\ \bibinfo {pages} {126005} (\bibinfo {year} {2006})},\ \Eprint {http://arxiv.org/abs/hep-th/0605182} {arXiv:hep-th/0605182} \BibitemShut {NoStop}%
\bibitem [{\citenamefont {Casalderrey-Solana}\ and\ \citenamefont {Teaney}(2006)}]{Casalderrey-Solana:2006fio}%
  \BibitemOpen
  \bibfield  {author} {\bibinfo {author} {\bibfnamefont {J.}~\bibnamefont {Casalderrey-Solana}}\ and\ \bibinfo {author} {\bibfnamefont {D.}~\bibnamefont {Teaney}},\ }\href {\doibase 10.1103/PhysRevD.74.085012} {\bibfield  {journal} {\bibinfo  {journal} {Phys. Rev. D}\ }\textbf {\bibinfo {volume} {74}},\ \bibinfo {pages} {085012} (\bibinfo {year} {2006})},\ \Eprint {http://arxiv.org/abs/hep-ph/0605199} {arXiv:hep-ph/0605199} \BibitemShut {NoStop}%
\bibitem [{\citenamefont {Gubser}(2008)}]{Gubser:2006nz}%
  \BibitemOpen
  \bibfield  {author} {\bibinfo {author} {\bibfnamefont {S.~S.}\ \bibnamefont {Gubser}},\ }\href {\doibase 10.1016/j.nuclphysb.2007.09.017} {\bibfield  {journal} {\bibinfo  {journal} {Nucl. Phys. B}\ }\textbf {\bibinfo {volume} {790}},\ \bibinfo {pages} {175} (\bibinfo {year} {2008})},\ \Eprint {http://arxiv.org/abs/hep-th/0612143} {arXiv:hep-th/0612143} \BibitemShut {NoStop}%
\bibitem [{\citenamefont {Casalderrey-Solana}\ and\ \citenamefont {Teaney}(2007)}]{Casalderrey-Solana:2007ahi}%
  \BibitemOpen
  \bibfield  {author} {\bibinfo {author} {\bibfnamefont {J.}~\bibnamefont {Casalderrey-Solana}}\ and\ \bibinfo {author} {\bibfnamefont {D.}~\bibnamefont {Teaney}},\ }\href {\doibase 10.1088/1126-6708/2007/04/039} {\bibfield  {journal} {\bibinfo  {journal} {JHEP}\ }\textbf {\bibinfo {volume} {04}},\ \bibinfo {pages} {039} (\bibinfo {year} {2007})},\ \Eprint {http://arxiv.org/abs/hep-th/0701123} {arXiv:hep-th/0701123} \BibitemShut {NoStop}%
\bibitem [{\citenamefont {Brambilla}\ \emph {et~al.}(2021)\citenamefont {Brambilla}, \citenamefont {Escobedo}, \citenamefont {Strickland}, \citenamefont {Vairo}, \citenamefont {Vander~Griend},\ and\ \citenamefont {Weber}}]{Brambilla:2021wkt}%
  \BibitemOpen
  \bibfield  {author} {\bibinfo {author} {\bibfnamefont {N.}~\bibnamefont {Brambilla}}, \bibinfo {author} {\bibfnamefont {M.~A.}\ \bibnamefont {Escobedo}}, \bibinfo {author} {\bibfnamefont {M.}~\bibnamefont {Strickland}}, \bibinfo {author} {\bibfnamefont {A.}~\bibnamefont {Vairo}}, \bibinfo {author} {\bibfnamefont {P.}~\bibnamefont {Vander~Griend}}, \ and\ \bibinfo {author} {\bibfnamefont {J.~H.}\ \bibnamefont {Weber}},\ }\href {\doibase 10.1103/PhysRevD.104.094049} {\bibfield  {journal} {\bibinfo  {journal} {Phys. Rev. D}\ }\textbf {\bibinfo {volume} {104}},\ \bibinfo {pages} {094049} (\bibinfo {year} {2021})},\ \Eprint {http://arxiv.org/abs/2107.06222} {arXiv:2107.06222 [hep-ph]} \BibitemShut {NoStop}%
\bibitem [{\citenamefont {Miura}\ \emph {et~al.}(2022)\citenamefont {Miura}, \citenamefont {Akamatsu}, \citenamefont {Asakawa},\ and\ \citenamefont {Kaida}}]{Miura:2022arv}%
  \BibitemOpen
  \bibfield  {author} {\bibinfo {author} {\bibfnamefont {T.}~\bibnamefont {Miura}}, \bibinfo {author} {\bibfnamefont {Y.}~\bibnamefont {Akamatsu}}, \bibinfo {author} {\bibfnamefont {M.}~\bibnamefont {Asakawa}}, \ and\ \bibinfo {author} {\bibfnamefont {Y.}~\bibnamefont {Kaida}},\ }\href {\doibase 10.1103/PhysRevD.106.074001} {\bibfield  {journal} {\bibinfo  {journal} {Phys. Rev. D}\ }\textbf {\bibinfo {volume} {106}},\ \bibinfo {pages} {074001} (\bibinfo {year} {2022})},\ \Eprint {http://arxiv.org/abs/2205.15551} {arXiv:2205.15551 [nucl-th]} \BibitemShut {NoStop}%
\bibitem [{\citenamefont {Brambilla}\ \emph {et~al.}(2022)\citenamefont {Brambilla}, \citenamefont {Escobedo}, \citenamefont {Islam}, \citenamefont {Strickland}, \citenamefont {Tiwari}, \citenamefont {Vairo},\ and\ \citenamefont {Vander~Griend}}]{Brambilla:2022ynh}%
  \BibitemOpen
  \bibfield  {author} {\bibinfo {author} {\bibfnamefont {N.}~\bibnamefont {Brambilla}}, \bibinfo {author} {\bibfnamefont {M.~{\'A}.}\ \bibnamefont {Escobedo}}, \bibinfo {author} {\bibfnamefont {A.}~\bibnamefont {Islam}}, \bibinfo {author} {\bibfnamefont {M.}~\bibnamefont {Strickland}}, \bibinfo {author} {\bibfnamefont {A.}~\bibnamefont {Tiwari}}, \bibinfo {author} {\bibfnamefont {A.}~\bibnamefont {Vairo}}, \ and\ \bibinfo {author} {\bibfnamefont {P.}~\bibnamefont {Vander~Griend}},\ }\href {\doibase 10.1007/JHEP08(2022)303} {\bibfield  {journal} {\bibinfo  {journal} {JHEP}\ }\textbf {\bibinfo {volume} {08}},\ \bibinfo {pages} {303} (\bibinfo {year} {2022})},\ \bibinfo {note} {[Erratum: JHEP 11, 079 (2025)]},\ \Eprint {http://arxiv.org/abs/2205.10289} {arXiv:2205.10289 [hep-ph]} \BibitemShut {NoStop}%
\bibitem [{\citenamefont {Nijs}\ \emph {et~al.}(2024)\citenamefont {Nijs}, \citenamefont {Scheihing-Hitschfeld},\ and\ \citenamefont {Yao}}]{Nijs:2023dbc}%
  \BibitemOpen
  \bibfield  {author} {\bibinfo {author} {\bibfnamefont {G.}~\bibnamefont {Nijs}}, \bibinfo {author} {\bibfnamefont {B.}~\bibnamefont {Scheihing-Hitschfeld}}, \ and\ \bibinfo {author} {\bibfnamefont {X.}~\bibnamefont {Yao}},\ }\href {\doibase 10.1103/PhysRevD.109.094043} {\bibfield  {journal} {\bibinfo  {journal} {Phys. Rev. D}\ }\textbf {\bibinfo {volume} {109}},\ \bibinfo {pages} {094043} (\bibinfo {year} {2024})},\ \Eprint {http://arxiv.org/abs/2310.09325} {arXiv:2310.09325 [hep-ph]} \BibitemShut {NoStop}%
\bibitem [{\citenamefont {Nijs}\ \emph {et~al.}(2023)\citenamefont {Nijs}, \citenamefont {Scheihing-Hitschfeld},\ and\ \citenamefont {Yao}}]{Nijs:2023dks}%
  \BibitemOpen
  \bibfield  {author} {\bibinfo {author} {\bibfnamefont {G.}~\bibnamefont {Nijs}}, \bibinfo {author} {\bibfnamefont {B.}~\bibnamefont {Scheihing-Hitschfeld}}, \ and\ \bibinfo {author} {\bibfnamefont {X.}~\bibnamefont {Yao}},\ }\href {\doibase 10.1007/JHEP06(2023)007} {\bibfield  {journal} {\bibinfo  {journal} {JHEP}\ }\textbf {\bibinfo {volume} {06}},\ \bibinfo {pages} {007} (\bibinfo {year} {2023})},\ \Eprint {http://arxiv.org/abs/2304.03298} {arXiv:2304.03298 [hep-ph]} \BibitemShut {NoStop}%
\bibitem [{\citenamefont {Scheihing-Hitschfeld}\ and\ \citenamefont {Yao}(2023{\natexlab{a}})}]{Scheihing-Hitschfeld:2022xqx}%
  \BibitemOpen
  \bibfield  {author} {\bibinfo {author} {\bibfnamefont {B.}~\bibnamefont {Scheihing-Hitschfeld}}\ and\ \bibinfo {author} {\bibfnamefont {X.}~\bibnamefont {Yao}},\ }\href {\doibase 10.1103/PhysRevLett.130.052302} {\bibfield  {journal} {\bibinfo  {journal} {Phys. Rev. Lett.}\ }\textbf {\bibinfo {volume} {130}},\ \bibinfo {pages} {052302} (\bibinfo {year} {2023}{\natexlab{a}})},\ \Eprint {http://arxiv.org/abs/2205.04477} {arXiv:2205.04477 [hep-ph]} \BibitemShut {NoStop}%
\bibitem [{\citenamefont {Scheihing-Hitschfeld}\ and\ \citenamefont {Yao}(2023{\natexlab{b}})}]{Scheihing-Hitschfeld:2023tuz}%
  \BibitemOpen
  \bibfield  {author} {\bibinfo {author} {\bibfnamefont {B.}~\bibnamefont {Scheihing-Hitschfeld}}\ and\ \bibinfo {author} {\bibfnamefont {X.}~\bibnamefont {Yao}},\ }\href {\doibase 10.1103/PhysRevD.108.054024} {\bibfield  {journal} {\bibinfo  {journal} {Phys. Rev. D}\ }\textbf {\bibinfo {volume} {108}},\ \bibinfo {pages} {054024} (\bibinfo {year} {2023}{\natexlab{b}})},\ \bibinfo {note} {[Erratum: Phys.Rev.D 109, 099902 (2024)]},\ \Eprint {http://arxiv.org/abs/2306.13127} {arXiv:2306.13127 [hep-ph]} \BibitemShut {NoStop}%
\bibitem [{\citenamefont {Binder}\ \emph {et~al.}(2022)\citenamefont {Binder}, \citenamefont {Mukaida}, \citenamefont {Scheihing-Hitschfeld},\ and\ \citenamefont {Yao}}]{Binder:2021otw}%
  \BibitemOpen
  \bibfield  {author} {\bibinfo {author} {\bibfnamefont {T.}~\bibnamefont {Binder}}, \bibinfo {author} {\bibfnamefont {K.}~\bibnamefont {Mukaida}}, \bibinfo {author} {\bibfnamefont {B.}~\bibnamefont {Scheihing-Hitschfeld}}, \ and\ \bibinfo {author} {\bibfnamefont {X.}~\bibnamefont {Yao}},\ }\href {\doibase 10.1007/JHEP01(2022)137} {\bibfield  {journal} {\bibinfo  {journal} {JHEP}\ }\textbf {\bibinfo {volume} {01}},\ \bibinfo {pages} {137} (\bibinfo {year} {2022})},\ \Eprint {http://arxiv.org/abs/2107.03945} {arXiv:2107.03945 [hep-ph]} \BibitemShut {NoStop}%
\bibitem [{\citenamefont {Brambilla}\ \emph {et~al.}(2023)\citenamefont {Brambilla}, \citenamefont {Escobedo}, \citenamefont {Islam}, \citenamefont {Strickland}, \citenamefont {Tiwari}, \citenamefont {Vairo},\ and\ \citenamefont {Vander~Griend}}]{Brambilla:2023hkw}%
  \BibitemOpen
  \bibfield  {author} {\bibinfo {author} {\bibfnamefont {N.}~\bibnamefont {Brambilla}}, \bibinfo {author} {\bibfnamefont {M.~{\'A}.}\ \bibnamefont {Escobedo}}, \bibinfo {author} {\bibfnamefont {A.}~\bibnamefont {Islam}}, \bibinfo {author} {\bibfnamefont {M.}~\bibnamefont {Strickland}}, \bibinfo {author} {\bibfnamefont {A.}~\bibnamefont {Tiwari}}, \bibinfo {author} {\bibfnamefont {A.}~\bibnamefont {Vairo}}, \ and\ \bibinfo {author} {\bibfnamefont {P.}~\bibnamefont {Vander~Griend}},\ }\href {\doibase 10.1103/PhysRevD.108.L011502} {\bibfield  {journal} {\bibinfo  {journal} {Phys. Rev. D}\ }\textbf {\bibinfo {volume} {108}},\ \bibinfo {pages} {L011502} (\bibinfo {year} {2023})},\ \Eprint {http://arxiv.org/abs/2302.11826} {arXiv:2302.11826 [hep-ph]} \BibitemShut {NoStop}%
\bibitem [{\citenamefont {Brambilla}\ \emph {et~al.}(2024)\citenamefont {Brambilla}, \citenamefont {Magorsch}, \citenamefont {Strickland}, \citenamefont {Vairo},\ and\ \citenamefont {Vander~Griend}}]{Brambilla:2024tqg}%
  \BibitemOpen
  \bibfield  {author} {\bibinfo {author} {\bibfnamefont {N.}~\bibnamefont {Brambilla}}, \bibinfo {author} {\bibfnamefont {T.}~\bibnamefont {Magorsch}}, \bibinfo {author} {\bibfnamefont {M.}~\bibnamefont {Strickland}}, \bibinfo {author} {\bibfnamefont {A.}~\bibnamefont {Vairo}}, \ and\ \bibinfo {author} {\bibfnamefont {P.}~\bibnamefont {Vander~Griend}},\ }\href {\doibase 10.1103/PhysRevD.109.114016} {\bibfield  {journal} {\bibinfo  {journal} {Phys. Rev. D}\ }\textbf {\bibinfo {volume} {109}},\ \bibinfo {pages} {114016} (\bibinfo {year} {2024})},\ \Eprint {http://arxiv.org/abs/2403.15545} {arXiv:2403.15545 [hep-ph]} \BibitemShut {NoStop}%
\bibitem [{\citenamefont {Brambilla}\ \emph {et~al.}(2026{\natexlab{a}})\citenamefont {Brambilla}, \citenamefont {Magorsch},\ and\ \citenamefont {Vairo}}]{Brambilla:2025sis}%
  \BibitemOpen
  \bibfield  {author} {\bibinfo {author} {\bibfnamefont {N.}~\bibnamefont {Brambilla}}, \bibinfo {author} {\bibfnamefont {T.}~\bibnamefont {Magorsch}}, \ and\ \bibinfo {author} {\bibfnamefont {A.}~\bibnamefont {Vairo}},\ }\href {\doibase 10.1007/JHEP04(2026)007} {\bibfield  {journal} {\bibinfo  {journal} {JHEP}\ }\textbf {\bibinfo {volume} {04}},\ \bibinfo {pages} {007} (\bibinfo {year} {2026}{\natexlab{a}})},\ \Eprint {http://arxiv.org/abs/2508.11743} {arXiv:2508.11743 [hep-ph]} \BibitemShut {NoStop}%
\bibitem [{\citenamefont {Brambilla}\ \emph {et~al.}(2025)\citenamefont {Brambilla}, \citenamefont {Panayiotou}, \citenamefont {S{\"a}ppi},\ and\ \citenamefont {Vairo}}]{Brambilla:2025xnw}%
  \BibitemOpen
  \bibfield  {author} {\bibinfo {author} {\bibfnamefont {N.}~\bibnamefont {Brambilla}}, \bibinfo {author} {\bibfnamefont {P.}~\bibnamefont {Panayiotou}}, \bibinfo {author} {\bibfnamefont {S.}~\bibnamefont {S{\"a}ppi}}, \ and\ \bibinfo {author} {\bibfnamefont {A.}~\bibnamefont {Vairo}},\ }\href {\doibase 10.1007/JHEP08(2025)219} {\bibfield  {journal} {\bibinfo  {journal} {JHEP}\ }\textbf {\bibinfo {volume} {08}},\ \bibinfo {pages} {219} (\bibinfo {year} {2025})},\ \Eprint {http://arxiv.org/abs/2505.16604} {arXiv:2505.16604 [hep-ph]} \BibitemShut {NoStop}%
\bibitem [{\citenamefont {Brambilla}\ \emph {et~al.}(2026{\natexlab{b}})\citenamefont {Brambilla}, \citenamefont {Lin}, \citenamefont {Magorsch},\ and\ \citenamefont {Vairo}}]{Brambilla:2026fxa}%
  \BibitemOpen
  \bibfield  {author} {\bibinfo {author} {\bibfnamefont {N.}~\bibnamefont {Brambilla}}, \bibinfo {author} {\bibfnamefont {A.~Y.-T.}\ \bibnamefont {Lin}}, \bibinfo {author} {\bibfnamefont {T.}~\bibnamefont {Magorsch}}, \ and\ \bibinfo {author} {\bibfnamefont {A.}~\bibnamefont {Vairo}},\ }\href@noop {} {\  (\bibinfo {year} {2026}{\natexlab{b}})},\ \Eprint {http://arxiv.org/abs/2611.00194} {arXiv:2611.00194 [hep-ph]} \BibitemShut {NoStop}%
\bibitem [{\citenamefont {Hammou}\ and\ \citenamefont {Gossiaux}(2026)}]{Hammou:2026ecw}%
  \BibitemOpen
  \bibfield  {author} {\bibinfo {author} {\bibfnamefont {A.~D.}\ \bibnamefont {Hammou}}\ and\ \bibinfo {author} {\bibfnamefont {P.~B.}\ \bibnamefont {Gossiaux}},\ }\href@noop {} {\  (\bibinfo {year} {2026})},\ \Eprint {http://arxiv.org/abs/2608.17372} {arXiv:2608.17372 [hep-ph]} \BibitemShut {NoStop}%
\bibitem [{\citenamefont {Hammou}\ \emph {et~al.}(2026)\citenamefont {Hammou}, \citenamefont {Blaizot}, \citenamefont {Gossiaux},\ and\ \citenamefont {Gousset}}]{Hammou:2026yqh}%
  \BibitemOpen
  \bibfield  {author} {\bibinfo {author} {\bibfnamefont {A.~D.}\ \bibnamefont {Hammou}}, \bibinfo {author} {\bibfnamefont {J.-P.}\ \bibnamefont {Blaizot}}, \bibinfo {author} {\bibfnamefont {P.~B.}\ \bibnamefont {Gossiaux}}, \ and\ \bibinfo {author} {\bibfnamefont {T.}~\bibnamefont {Gousset}},\ }\href@noop {} {\  (\bibinfo {year} {2026})},\ \Eprint {http://arxiv.org/abs/2608.15347} {arXiv:2608.15347 [nucl-th]} \BibitemShut {NoStop}%
\bibitem [{\citenamefont {Daddi-Hammou}\ \emph {et~al.}(2026)\citenamefont {Daddi-Hammou}, \citenamefont {Delorme}, \citenamefont {Blaizot}, \citenamefont {Gossiaux},\ and\ \citenamefont {Gousset}}]{Daddi-Hammou:2025hdz}%
  \BibitemOpen
  \bibfield  {author} {\bibinfo {author} {\bibfnamefont {A.}~\bibnamefont {Daddi-Hammou}}, \bibinfo {author} {\bibfnamefont {S.}~\bibnamefont {Delorme}}, \bibinfo {author} {\bibfnamefont {J.-P.}\ \bibnamefont {Blaizot}}, \bibinfo {author} {\bibfnamefont {P.~B.}\ \bibnamefont {Gossiaux}}, \ and\ \bibinfo {author} {\bibfnamefont {T.}~\bibnamefont {Gousset}},\ }\href {\doibase 10.1103/kyc5-mrj3} {\bibfield  {journal} {\bibinfo  {journal} {Phys. Rev. D}\ }\textbf {\bibinfo {volume} {113}},\ \bibinfo {pages} {014017} (\bibinfo {year} {2026})},\ \Eprint {http://arxiv.org/abs/2506.19194} {arXiv:2506.19194 [hep-ph]} \BibitemShut {NoStop}%
\bibitem [{\citenamefont {Delorme}\ \emph {et~al.}(2024)\citenamefont {Delorme}, \citenamefont {Katz}, \citenamefont {Gousset}, \citenamefont {Gossiaux},\ and\ \citenamefont {Blaizot}}]{Delorme:2024rdo}%
  \BibitemOpen
  \bibfield  {author} {\bibinfo {author} {\bibfnamefont {S.}~\bibnamefont {Delorme}}, \bibinfo {author} {\bibfnamefont {R.}~\bibnamefont {Katz}}, \bibinfo {author} {\bibfnamefont {T.}~\bibnamefont {Gousset}}, \bibinfo {author} {\bibfnamefont {P.~B.}\ \bibnamefont {Gossiaux}}, \ and\ \bibinfo {author} {\bibfnamefont {J.-P.}\ \bibnamefont {Blaizot}},\ }\href {\doibase 10.1007/JHEP06(2024)060} {\bibfield  {journal} {\bibinfo  {journal} {JHEP}\ }\textbf {\bibinfo {volume} {06}},\ \bibinfo {pages} {060} (\bibinfo {year} {2024})},\ \Eprint {http://arxiv.org/abs/2402.04488} {arXiv:2402.04488 [hep-ph]} \BibitemShut {NoStop}%
\bibitem [{\citenamefont {S{\"o}derberg}(2021)}]{Soderberg:2021kne}%
  \BibitemOpen
  \bibfield  {author} {\bibinfo {author} {\bibfnamefont {A.}~\bibnamefont {S{\"o}derberg}},\ }\href {\doibase 10.1007/JHEP04(2021)087} {\bibfield  {journal} {\bibinfo  {journal} {JHEP}\ }\textbf {\bibinfo {volume} {04}},\ \bibinfo {pages} {087} (\bibinfo {year} {2021})},\ \Eprint {http://arxiv.org/abs/2102.00718} {arXiv:2102.00718 [hep-th]} \BibitemShut {NoStop}%
\bibitem [{\citenamefont {Rodriguez-Gomez}(2022)}]{Rodriguez-Gomez:2022gbz}%
  \BibitemOpen
  \bibfield  {author} {\bibinfo {author} {\bibfnamefont {D.}~\bibnamefont {Rodriguez-Gomez}},\ }\href {\doibase 10.1007/JHEP06(2022)071} {\bibfield  {journal} {\bibinfo  {journal} {JHEP}\ }\textbf {\bibinfo {volume} {06}},\ \bibinfo {pages} {071} (\bibinfo {year} {2022})},\ \Eprint {http://arxiv.org/abs/2202.03471} {arXiv:2202.03471 [hep-th]} \BibitemShut {NoStop}%
\bibitem [{\citenamefont {S{\"o}derberg~Rousu}(2023)}]{SoderbergRousu:2023zyj}%
  \BibitemOpen
  \bibfield  {author} {\bibinfo {author} {\bibfnamefont {A.}~\bibnamefont {S{\"o}derberg~Rousu}},\ }\href {\doibase 10.1007/JHEP10(2023)183} {\bibfield  {journal} {\bibinfo  {journal} {JHEP}\ }\textbf {\bibinfo {volume} {10}},\ \bibinfo {pages} {183} (\bibinfo {year} {2023})},\ \Eprint {http://arxiv.org/abs/2304.10239} {arXiv:2304.10239 [hep-th]} \BibitemShut {NoStop}%
\bibitem [{\citenamefont {Diatlyk}\ \emph {et~al.}(2024)\citenamefont {Diatlyk}, \citenamefont {Khanchandani}, \citenamefont {Popov},\ and\ \citenamefont {Wang}}]{Diatlyk:2024zkk}%
  \BibitemOpen
  \bibfield  {author} {\bibinfo {author} {\bibfnamefont {O.}~\bibnamefont {Diatlyk}}, \bibinfo {author} {\bibfnamefont {H.}~\bibnamefont {Khanchandani}}, \bibinfo {author} {\bibfnamefont {F.~K.}\ \bibnamefont {Popov}}, \ and\ \bibinfo {author} {\bibfnamefont {Y.}~\bibnamefont {Wang}},\ }\href {\doibase 10.1007/JHEP09(2024)006} {\bibfield  {journal} {\bibinfo  {journal} {JHEP}\ }\textbf {\bibinfo {volume} {09}},\ \bibinfo {pages} {006} (\bibinfo {year} {2024})},\ \Eprint {http://arxiv.org/abs/2404.05815} {arXiv:2404.05815 [hep-th]} \BibitemShut {NoStop}%
\bibitem [{\citenamefont {Kravchuk}\ \emph {et~al.}(2025)\citenamefont {Kravchuk}, \citenamefont {Radcliffe},\ and\ \citenamefont {Sinha}}]{Kravchuk:2024qoh}%
  \BibitemOpen
  \bibfield  {author} {\bibinfo {author} {\bibfnamefont {P.}~\bibnamefont {Kravchuk}}, \bibinfo {author} {\bibfnamefont {A.}~\bibnamefont {Radcliffe}}, \ and\ \bibinfo {author} {\bibfnamefont {R.}~\bibnamefont {Sinha}},\ }\href {\doibase 10.1088/1751-8121/ae14c5} {\bibfield  {journal} {\bibinfo  {journal} {J. Phys. A}\ }\textbf {\bibinfo {volume} {58}},\ \bibinfo {pages} {465402} (\bibinfo {year} {2025})},\ \Eprint {http://arxiv.org/abs/2406.04561} {arXiv:2406.04561 [hep-th]} \BibitemShut {NoStop}%
\bibitem [{\citenamefont {Cuomo}\ \emph {et~al.}(2024)\citenamefont {Cuomo}, \citenamefont {He},\ and\ \citenamefont {Komargodski}}]{Cuomo:2024psk}%
  \BibitemOpen
  \bibfield  {author} {\bibinfo {author} {\bibfnamefont {G.}~\bibnamefont {Cuomo}}, \bibinfo {author} {\bibfnamefont {Y.-C.}\ \bibnamefont {He}}, \ and\ \bibinfo {author} {\bibfnamefont {Z.}~\bibnamefont {Komargodski}},\ }\href {\doibase 10.1007/JHEP11(2024)061} {\bibfield  {journal} {\bibinfo  {journal} {JHEP}\ }\textbf {\bibinfo {volume} {11}},\ \bibinfo {pages} {061} (\bibinfo {year} {2024})},\ \Eprint {http://arxiv.org/abs/2406.10186} {arXiv:2406.10186 [hep-th]} \BibitemShut {NoStop}%
\bibitem [{\citenamefont {Albert}\ \emph {et~al.}(2026)\citenamefont {Albert}, \citenamefont {Forslund},\ and\ \citenamefont {Homrich}}]{Albert:2026utu}%
  \BibitemOpen
  \bibfield  {author} {\bibinfo {author} {\bibfnamefont {J.}~\bibnamefont {Albert}}, \bibinfo {author} {\bibfnamefont {M.}~\bibnamefont {Forslund}}, \ and\ \bibinfo {author} {\bibfnamefont {A.}~\bibnamefont {Homrich}},\ }\href@noop {} {\  (\bibinfo {year} {2026})},\ \Eprint {http://arxiv.org/abs/2611.33272} {arXiv:2611.33272 [hep-th]} \BibitemShut {NoStop}%
\bibitem [{\citenamefont {Albert}\ and\ \citenamefont {Homrich}(2026)}]{Albert:2026fqj}%
  \BibitemOpen
  \bibfield  {author} {\bibinfo {author} {\bibfnamefont {J.}~\bibnamefont {Albert}}\ and\ \bibinfo {author} {\bibfnamefont {A.}~\bibnamefont {Homrich}},\ }\href {\doibase 10.1103/6399-gw3k} {\bibfield  {journal} {\bibinfo  {journal} {Phys. Rev. Lett.}\ }\textbf {\bibinfo {volume} {137}},\ \bibinfo {pages} {041601} (\bibinfo {year} {2026})},\ \Eprint {http://arxiv.org/abs/2602.15097} {arXiv:2602.15097 [hep-th]} \BibitemShut {NoStop}%
\bibitem [{\citenamefont {Du~Plessis}\ and\ \citenamefont {Scheihing-Hitschfeld}(2026{\natexlab{a}})}]{DuPlessis:2026pyr}%
  \BibitemOpen
  \bibfield  {author} {\bibinfo {author} {\bibfnamefont {J.~F.}\ \bibnamefont {Du~Plessis}}\ and\ \bibinfo {author} {\bibfnamefont {B.}~\bibnamefont {Scheihing-Hitschfeld}},\ }\href {\doibase 10.1103/7fd5-1kq5} {\bibfield  {journal} {\bibinfo  {journal} {Phys. Rev. Lett.}\ }\textbf {\bibinfo {volume} {137}},\ \bibinfo {pages} {192302} (\bibinfo {year} {2026}{\natexlab{a}})},\ \Eprint {http://arxiv.org/abs/2604.21895} {arXiv:2604.21895 [hep-ph]} \BibitemShut {NoStop}%
\bibitem [{\citenamefont {Du~Plessis}\ and\ \citenamefont {Scheihing-Hitschfeld}(2026{\natexlab{b}})}]{DuPlessis:2026qvj}%
  \BibitemOpen
  \bibfield  {author} {\bibinfo {author} {\bibfnamefont {J.~F.}\ \bibnamefont {Du~Plessis}}\ and\ \bibinfo {author} {\bibfnamefont {B.}~\bibnamefont {Scheihing-Hitschfeld}},\ }\href@noop {} {\  (\bibinfo {year} {2026}{\natexlab{b}})},\ \Eprint {http://arxiv.org/abs/2610.03863} {arXiv:2610.03863 [hep-ph]} \BibitemShut {NoStop}%
\end{thebibliography}%

\appendix

\section{End Matter}

In this section we compare the two ways of defining the heavy quark potential in terms of Wilson loops that we mentioned in the main text. One is the rectangular Wilson loop we studied, which is straightforwardly formulated in real time as a singlet-to-singlet amplitude. The other is the correlation function of two Polyakov loops, which has a natural formulation in Euclidean time.

Let us first consider the definition in terms of Polyakov loops. It can be written as
\begin{equation}
	\langle W^\dagger( \vec{r} ) W(\vec{0}) \rangle_T \sim \exp \left( - \beta V_{P}(r) \right) \, ,
\end{equation}
where $W(\vec{x})$ is a Wilson loop (specifically, the Polyakov loop) that is centered at a spatial position $\vec{x}$ and winds around the periodic Euclidean time direction
\begin{equation}
	W(\vec{x}) = \frac{1}{N_c} {\rm Tr}_c \left[ {\rm P} \exp \left( i g \int_0^\beta d\tau A_4^a(\tau,\vec{x}) T^a \right) \right] \, .
\end{equation}
The average $\langle \cdot \rangle_T$ in the expression above stands for a Euclidean path integral on $S^1_\beta \times \mathbb{R}^3$, where $S^1_\beta$ is the thermal circle, around which Polyakov loops wind. ${\rm Tr}_c$ is a trace over color indices.

There is a different way of writing this expression, which is more revealing for our purposes. This requires us to make a small excursion into the operatorial definition of Wilson lines. At the level of operators acting on a Hilbert space (in any quantization scheme), a real-time timelike Wilson line can be written as
\begin{align}
    W_{ij}(t,0) &= {\rm P} \exp \left[ i g \int_0^t dt' A_0^a(t',\vec{x}) T_F^a \right]_{ij} \nonumber \\
    &= e^{i t H } \left[e^{- i t (H \mathbbm{1} - g A_0^a(\vec{0}) T_F^a ) }\right]_{ij} \,, \label{eq:W-as-eiHt}
\end{align}
and a Euclidean temporal Wilson line can be written as
\begin{align}
    W_{ij}(\tau,0) &= {\rm P} \exp \left[ i g \int_0^\tau d\tau' A_4^a(\tau',\vec{x}) T_F^a \right]_{ij} \nonumber \\ 
    &= e^{\tau H} \left[e^{- \tau (H \mathbbm{1} - i g A_4^a(\vec{0}) T_F^a ) }\right]_{ij} \,. \label{eq:W-as-etauH}
\end{align}
Note that in going between real and imaginary time gauge fields one has $A_4 = i A_0$. We have introduced $H$ as the Hamiltonian describing the evolution of the medium in the absence of static color charges. We have also used $\mathbbm{1}$ to denote the identity matrix in color space.

In other words, what a Wilson line encodes is that, when a fundamental representation color charge is present, the Hamiltonian that evolves the medium is effectively given by $[H \mathbbm{1} - g A_0^a(\vec{0}) T^a_F ]_{ij}$. When two static color charges are present (concretely, one in the fundamental and another in the anti-fundamental representation) separated by a distance $\vec{r}$, the evolution operator in imaginary time becomes
\begin{equation}
   \left[e^{- \tau (H - i g A_4^a(\vec{0}) T_F^a - i g A_4^a(\vec{r}) T_{\bar F}^a ) }\right]_{ij;\bar{k}\bar{l}} \label{eq:evol-operator-imag}
\end{equation}
where $ij$ refer to the indices of the fundamental representation charge, and $\bar{k}\bar{l}$ to the anti-fundamental ones. We have omitted the identity matrices.

The Polyakov loop correlator can then be written as a trace over states and color indices
\begin{align}
    &\langle W^\dagger( \vec{r} ) W(0) \rangle_T \nonumber \\ &= \frac{1}{Z} {\rm Tr}_{\mathcal{H}} \! \left[ \mathcal{T}_E \{ W^\dagger(\vec{r}) W(\vec{0}) \} e^{-\beta H} \right]
    \nonumber \\ &= \frac{1}{Z} \frac{1}{N_c^2} {\rm Tr}_{\mathcal{H}} \! \left[ \left[e^{- \beta (H - i g A_4^a(\vec{0}) T_F^a - i g A_4^a(\vec{r}) T_{\bar F}^a )}\right]_{ii;\bar{k}\bar{k}} \right] \, ,
\end{align}
where the states in the sum ${\rm Tr}_{\mathcal{H}}$ satisfy the non-Abelian Gauss law constraint accounting for the static charges. $\mathcal{T}_E$ is a Euclidean time-ordering symbol. The traces over color indices are written explicitly as sums over repeated indices. $Z = {\rm Tr}_{\mathcal{H}} [e^{-\beta H} ] $ is used as a normalization prefactor.

With this definition of the heavy quark-antiquark potential, it is clear that the heavy quarks are interacting with the medium at all times. A spectral decomposition of this expectation value has to be done in terms of states that satisfy the Gauss law constraint, which are not states with a definite energy or momentum from the point of view of the stress-tensor operator that describes the medium in isolation. 
In particular, projection operations that seek to isolate the momentum propagating in the medium in regions away from the charges will have nontrivial overlaps with the states that take part in the aforementioned spectral decomposition. Dynamically, this can be given a transparent interpretation by deforming the Polyakov loop into real time, even at the level of one such loop, and forming the configuration discussed in~\cite{Rajagopal:2025ukd,DuPlessis:2026pyr,DuPlessis:2026qvj} in the zero velocity case. By doing this, we see that individual heavy quarks (and the medium) change their momentum dynamically if they start from a state with a well-defined momentum, because the momentum of the medium is not a good quantum number of the time evolution operator with the color source taken into account. Momentum conservation then dictates that if one measures a change in the heavy quark momentum, there has to be a corresponding change in the medium.

The situation for the case of the rectangular Wilson loop we have calculated in this work is qualitatively different. The expectation value $W_\Box(t,r)$ that we have considered in the main text is defined from the Wilson loop operator
\begin{equation}
    W[\mathcal{C}_{\Box(t,r)}] = \frac{1}{N_c} {\rm Tr}_c \left[ {\rm P} \exp \left( i g \int_{\mathcal{C}_{\Box(t,r)}} dx^\mu A_\mu^a T_F^a \right) \right]
\end{equation}
where $\mathcal{C}_{\Box(t,r)}$ is a rectangular path in spacetime described by four straight segments:
\begin{enumerate}
    \item From $(0,\vec{0})$ to $(t,\vec{0})$,
    \item from $(t,\vec{0})$ to $(t,\vec{r})$,
    \item from $(t,\vec{r})$ to $(0,\vec{r})$,
    \item and from $(0,\vec{r})$ to $(0,\vec{0})$.
\end{enumerate}
Concretely, we have
\begin{align}
    &W_\Box(t,r) =  \frac{1}{Z} {\rm Tr}_{\mathcal{H}} \! \left[ \mathcal{T} \{W[\mathcal{C}_{\Box(t,r)}]\} e^{-\beta H} \right] \\
    &= \frac{1}{Z}  {\rm Tr}_{\mathcal{H}} \! \bigg[ e^{i t H} W_{\bar{k} i}(\vec{r},\vec{0})  \nonumber \\ 
    & \qquad\qquad\quad
    \times \left[e^{- it (H - i g A_4^a(\vec{0}) T_F^a - i g A_4^a(\vec{r}) T_{\bar F}^a ) }\right]_{ij;\bar{k}\bar{l}}
    \nonumber \\ 
    & \qquad\qquad\qquad\qquad\qquad\qquad\qquad
    \times W_{j\bar{l}}(\vec{0},\vec{r}) e^{-\beta H} \bigg] \nonumber \, ,
\end{align}
where we have included the time-ordering symbol $\mathcal{T}$ explicitly in the first line, to emphasize that operators on both sides of the Wilson loop are evolved forward in time simultaneously. In the last equality we have rewritten the expectation value in terms of the real-time counterpart of the evolution operator in~\eqref{eq:evol-operator-imag}. In this way, we are highlighting that the time evolution operator going forward in time from $0$ to $t$ is the same as the one that defines the Polyakov loop correlator; whereas the backward time evolution and the thermal state are prepared with $H$ alone. The notational cost of doing this is that we have to write the straight fundamental Wilson lines along spatial directions $W_{\bar{k}i}(\vec{r},\vec{0})$ and $W_{j\bar{l}}(\vec{0},\vec{r})$ (from $\vec{0}$ to $\vec{r}$ and from $\vec{r}$ to $\vec{0}$, respectively) explicitly. The order of the color indices matches the order of appearance of the position arguments. Both have been stripped of their time evolution, and so they appear at $t=0$.

The qualitative difference we mentioned at the beginning of the previous paragraph becomes apparent now: instead of the free energy of two static charges, what the rectangular Wilson loop is calculating is the product of an amplitude where a heavy quark-antiquark pair appears in spacetime, propagates for a time $t$, and then disappears, with a complex conjugate amplitude where no heavy quarks are present, and then this product is averaged over a thermal ensemble defined by the Hamiltonian without static charges. In particular, the momentum of the medium is a good quantum number for both the initial state ensemble and for the time evolution in the complex conjugate amplitude. This means that when one calculates the thermal average of $\mathcal{T} \{W[\mathcal{C}_{\Box(t,r)}]\}$, one is considering an average over processes where the initial and final states have the same momentum within each term in the sum. Schematically, what is being calculated is
\begin{equation}
    W_\Box = \sum_{n, \vec{P} } e^{-\beta E_n(\vec{P}) }  \langle \vec{P},n | \mathcal{T} \{W[\mathcal{C}_{\Box(t,r)}]\} | \vec{P}, n \rangle \, ,   \label{eq:spectral}
\end{equation}
where $| \vec{P}, n \rangle$ and $E_n(\vec{P})$ are eigenstates and eigenvalues of the gauge theory, labeled by their total momentum $\vec{P}$ and a formal label $n$. 

Effectively, for each term in the sum, $| \vec{P}, n \rangle$ defines the state of the system at the time when the Wilson loop starts, and after evolving for a time $t$ by acting with the Wilson loop operator, the resulting state gets projected onto its initial condition. Consequently, $W_\Box$ \emph{only} describes physical processes where no net momentum exchange with the medium takes place (consistent with Eq.~\eqref{eq:amplitude-momentum}). In the dual, gravitational description this is encoded in the fact that the string configurations have to be connected and form a single surface. Momentum conservation on the worldsheet then enforces that any momentum flowing out of one of the Wilson lines ends up at the other line, without ever depositing it into the medium.

\end{document}